\documentclass[11pt]{article}

\usepackage[margin=1in]{geometry}
\usepackage[T1]{fontenc}
\usepackage[utf8]{inputenc}
\usepackage{lmodern}
\usepackage{amsmath,amssymb}
\usepackage{etoolbox}
\usepackage{CJKutf8}
\makeatletter
\ifdefined\pdfnobuiltintounicode
  \pretocmd{\CJK@addcmap}{\pdfnobuiltintounicode\font@name}{}{}
\fi
\makeatother
\usepackage{graphicx}
\usepackage[font=small]{caption}
\usepackage{float}
\usepackage{placeins}
\usepackage{xspace}
\usepackage[backend=biber,style=nature,isbn=false]{biblatex}
\usepackage[hidelinks]{hyperref}

\let\cite\parencite
\newcommand{\mj}{\ensuremath{M_{\rm J}}}
\newcommand{\qd}{\ensuremath{q\simeq0.02\mbox{--}0.05}\xspace}

\title{A Super-Exponential Cutoff in the Exoplanet Mass-Ratio Distribution from Gaia DR4}
\author{Keming Zhang (\begin{CJK*}{UTF8}{gkai}\upshape 张可名\end{CJK*})$^{*}$\\[0.4em]
\small Institute for Advanced Study, 1 Einstein Drive, Princeton, NJ 08540, USA\\
\small NASA Hubble Fellowship Program Sagan Fellow\\[0.4em]
\normalsize $^{*}$\,Corresponding author\quad\href{mailto:kemingz@ias.edu}{kemingz@ias.edu}}
\date{}

\begin{document}
\maketitle
\brokenpenalty=10000

\begingroup
\bfseries\boldmath
\noindent
Brown dwarfs are rare as companions to Sun-like stars.
Recent studies have favoured interpreting this brown dwarf desert as a mass-ratio desert, but the precise desert shape remains unknown.
Here we perform a detailed characterization of the mass-ratio desert via a hierarchical probabilistic analysis of Gaia DR4 astrometry of two million stars.
The drop-off into the mass-ratio desert, with its minimum at $q\simeq0.02$, is much steeper on the planetary side compared to the stellar-binary side.
The planetary population exhibits a super-exponential cutoff at a characteristic companion-to-host mass ratio $q_c\simeq0.01$.
The cutoff mass ratio increases with host metallicity but is favoured to be invariant to host mass ($0.5\text{--}2.0\,M_\odot$) and orbital period ($0.5\text{--}10$\,yr).
On the other hand, the pre-cutoff planet occurrence rate density rises with host metallicity, host mass, and companion orbital period, but the host-mass dependence weakens with increasing host metallicity (and vice versa).
Due to the steepness of the planetary cutoff, the transition between companions formed via core accretion and gravitational instability occurs over a narrow range of mass ratios near the desert floor, thereby supporting $q\lesssim0.02$ as part of a formation-based definition of an exoplanet.

\endgroup

\section*{Introduction}
Early radial-velocity surveys have found a dearth of brown dwarfs in close orbits around Sun-like stars, as compared to the more abundant giant-planet and stellar-companion populations \cite{marcy_planets_2000,grether_how_2006}.
This brown dwarf desert has been suggested as a transition regime between two distinct formation mechanisms \cite{schlaufman_evidence_2018,cui_universal_2026}, one involving bottom-up core accretion \cite{pollack_formation_1996}, with the other one involving top-down fragmentation through gravitational instability \cite{kratter_gravitational_2016}.
The observation that this dividing line appears to be associated with a transition in the host star metallicity \cite{schlaufman_evidence_2018,giacalone_transition_2026} further corroborates the hypothesis that companions below this desert are formed via some bottom-up process that benefits from an abundance of solids.
Nevertheless, the current IAU working definition of an exoplanet \cite{lecavelier_des_etangs_iau_2022} does not relate to the formation mechanism but instead imposes a maximum physical mass of $13\,\mj$, which is the mass limit for deuterium fusion \cite{burrows_theory_2001,spiegel_deuterium-burning_2011}.
A formation-based definition of an exoplanet tied to the brown dwarf desert is challenged by the fact that the location of the desert appears to change with the host star mass, whereas the desert itself is not completely dry \cite{lecavelier_des_etangs_iau_2022}.

In the past few years, evidence has emerged that the brown dwarf desert may be a desert in the mass ratio, which would simultaneously solve both of the aforementioned challenges.
Determining whether the brown dwarf desert is a mass or mass-ratio desert requires studying companion demographics around host stars away from a solar mass.
\textcite{duchene_low-mass_2023} examined the mass-ratio distribution of directly imaged companions around intermediate-mass stars ($\sim1.75$--$4.5\,M_\odot$) and identified a deficit at \qd, which matches the brown dwarf desert around Sun-like stars in the mass ratio.
On the low-mass end, \textcite{zhang_brown-dwarf_2025} analysed the companion mass-ratio distribution for microlensing hosts, around half of which are M dwarfs, and found a similar deficit at $0.017\lesssim q\lesssim0.047$.
Notably, \textcite{zhang_brown-dwarf_2025} demonstrated a steep truncation of the planet mass-ratio distribution near or below $q\simeq0.02$, where the occurrence rate density drops by approximately an order of magnitude.
On this basis, Zhang proposed that $q<0.02$ could serve as part of a formation-based definition of an exoplanet.

Astrometry provides another useful approach.
Using Hipparcos and pre-DR4 Gaia constraints, \textcite{thompson_brown_2026} reported a desert minimum at $q=1.79^{+0.26}_{-0.21}\%$, which they found to be consistent with a common location across M- to B-type hosts.
Combining radial velocities with astrometry, \textcite{zandt_giant_2026} inferred a desert lower edge at $q=1.6^{+0.4}_{-0.3}\%$ and found the desert to be more sharply defined in mass ratio than in companion mass (see also \textcite{an_orbits_2025}).
Using approximately 1,800 Gaia DR4 companions \cite{gaia_collaboration_gaia_2016,gaia_collaboration_gaia_2026} below $120\,\mj$ orbiting G9--M1.5 dwarfs with spectroscopic metallicities, the Gaia Collaboration found a minimum at $q\simeq2.5\%$ and the steepest change in mean host metallicity at $q\simeq2.8\%$ \cite{segransan_gaia_2026}.
Nevertheless, the minimum depends on both the decline of the planetary population and the emergence of the low-mass tail of the stellar-binary population.
Therefore, resolving the shape of the desert is necessary to determine the limits of planet formation.

\section*{Searching for companions in two million stars}

We investigate the companion mass-ratio distribution in general, and the precise shape of the desert in particular, using Gaia DR4 epoch astrometry \cite{gaia_collaboration_gaia_2016,gaia_collaboration_gaia_2026}.
As the first step, we selected 2,066,393 Gaia DR4 sources with $G<16$, extinction $A_{\rm V}<0.05$\,mag, and at least 12 usable transits, excluding sources on the white-dwarf sequence (Figure~\ref{fig:1}a) and those in crowded regions.
We then selected 250,922 sources for which allowing for a circular-orbit companion substantially improved the astrometric fit over a single-star model (\nameref{sec:methods}).
This initial selection is denoted by $K>0$, where $K$ is the nominal number of companions.

We subsequently rejected 27,167 sources for which a second Keplerian orbit significantly improved the fit (referred to as the $K>1$ sample).
This two-orbit veto is introduced to prevent systematic residual structure from biasing the orbital fit of the dominant companion.
We further excluded 892 sources with best-fit orbital periods near $0.25$\,yr, where the Gaia scanning law produces an excess of detections, and 7 sources affected by perspective acceleration (\nameref{sec:methods}).
This leaves a final $K=1$ sample of 222,856 sources, each with one detectable companion in the epoch astrometry.
We perform injection--recovery tests to determine the probability that a companion would enter the $K=1$ sample, which includes passing the $K>0$ selection and surviving the $K>1$ veto.
Therefore, the population statistics we shall infer are specific to this single-dominant-companion population, as we preferentially reject, for example, some multi-planet systems and planets within binary systems.

We then infer the physical properties of each $K=1$ source by first fitting its DR4 epoch astrometry with a full Keplerian orbit, allowing for $0.2<P<100$\,yr and $0<e<0.95$.
Crucially, astrometry constrains the angular semimajor axis of the photocentre orbit, which leaves the companion-to-host mass ratio degenerate with the flux ratio \cite{shahaf_triage_2019}.
For example, the photocentre is expected to remain stationary for equal-mass equal-brightness binaries, as the photocentre coincides exactly with the centre of mass.
On the other hand, a tiny photocentre orbit can be explained by either a dark planetary companion or a near-equal-mass binary (e.g., \cite{marcussen_spectroscopic_2023}).

To illustrate the degeneracy between near-equal-mass binaries and planetary companions, as an exploratory analysis, we first infer the mass ratio under the assumption that each companion is dark.
The host mass is estimated from its colour using simple empirical relationships.
In the colour--magnitude diagram (CMD), companions with dark-equivalent mass ratios $0.02<q_{\rm dark}<0.1$ clearly resolve into two distinct branches (Figure~\ref{fig:1}b,d).
The lower branch tracks single-star stellar isochrones, as expected if the companion is indeed dark.
The upper branch is offset from the lower single-star branch by 0.75 magnitudes, as expected for near-equal-mass binaries.
By comparison, the hosts for companions with $q_{\mathrm{dark}}<0.02$ are visibly more metal-rich along the single-star branch, with the upper twin-binary branch much less populated (Figure~\ref{fig:1}a,c).
These features are expected if the giant-planet population is indeed truncated around $q\simeq0.02$, as inferred from microlensing companion statistics \cite{zhang_brown-dwarf_2025}.

We infer the physical properties of each $K=1$ source probabilistically under distinct companion hypotheses (dark companions, main-sequence stars, evolved stars, and white dwarfs).
The companion-to-host mass ratio and flux ratio are inferred jointly, using stellar isochrone models constrained by the photocentre orbit, the position of the source on the CMD, and, where available, the spectroscopic metallicity and radial velocity (\nameref{sec:methods}).

With each companion characterized probabilistically, we then infer the population law
\begin{equation}
\label{eq:f3d}
    f(q, e, P \mid M_1, [\mathrm{M/H}]) =
    \frac{\partial^3 N_{\mathrm{comp}}}
         {\partial\log_{10}q\,\partial e\,\partial\log_{10}P},
\end{equation}
where $q=M_2/M_1$ is the companion-to-primary mass ratio, $e$ is the orbital eccentricity, $P$ is the orbital period, and $M_1$ and $[\mathrm{M/H}]$ are the primary mass and metallicity, respectively.
The likelihood of any proposed population law is straightforwardly evaluated via an importance reweighting \cite{hogg_inferring_2010,foreman-mackey_exoplanet_2014} of the physical parameter posteriors for individual sources, accounting for the probability that a companion passes the initial one-orbit selection and two-orbit veto stages.
As the degeneracy between twin-binaries and dark companions becomes increasingly severe for $(G_{\rm BP}-G_{\rm RP})_0\gtrsim2$, we focus the main population analysis on main-sequence hosts with masses of $0.5$--$2.0\,M_\odot$.

\section*{A steep cutoff to the exoplanet mass-ratio distribution}

The companion mass-ratio distribution exhibits a pronounced, asymmetric V-shaped desert (Figure~\ref{fig:2}a), under a weighted binned Poisson fit across host mass ($0.5\text{--}2.0\,M_\odot$), host metallicity ($-0.45<[\mathrm{M/H}]<+0.45$), and orbital period ($P=1\text{--}10$ yr).
The location of the desert minimum holds steady at $q\simeq0.02$ across host masses ($0.5$--$2.0\,M_\odot$; Figure~\ref{fig:2}c--g), which indicates that the ``brown dwarf desert'' is indeed a mass-ratio desert.
The decline towards the minimum is substantially steeper on the planetary side than on the stellar-binary side.
Besides the pronounced desert feature, we also recover a previously known excess of near-equal-mass binaries (e.g., \cite{raghavan_survey_2010,el-badry_discovery_2019,banik_strong_2024}).

\begin{figure}[p]
\centering
\includegraphics[width=.95\textwidth]{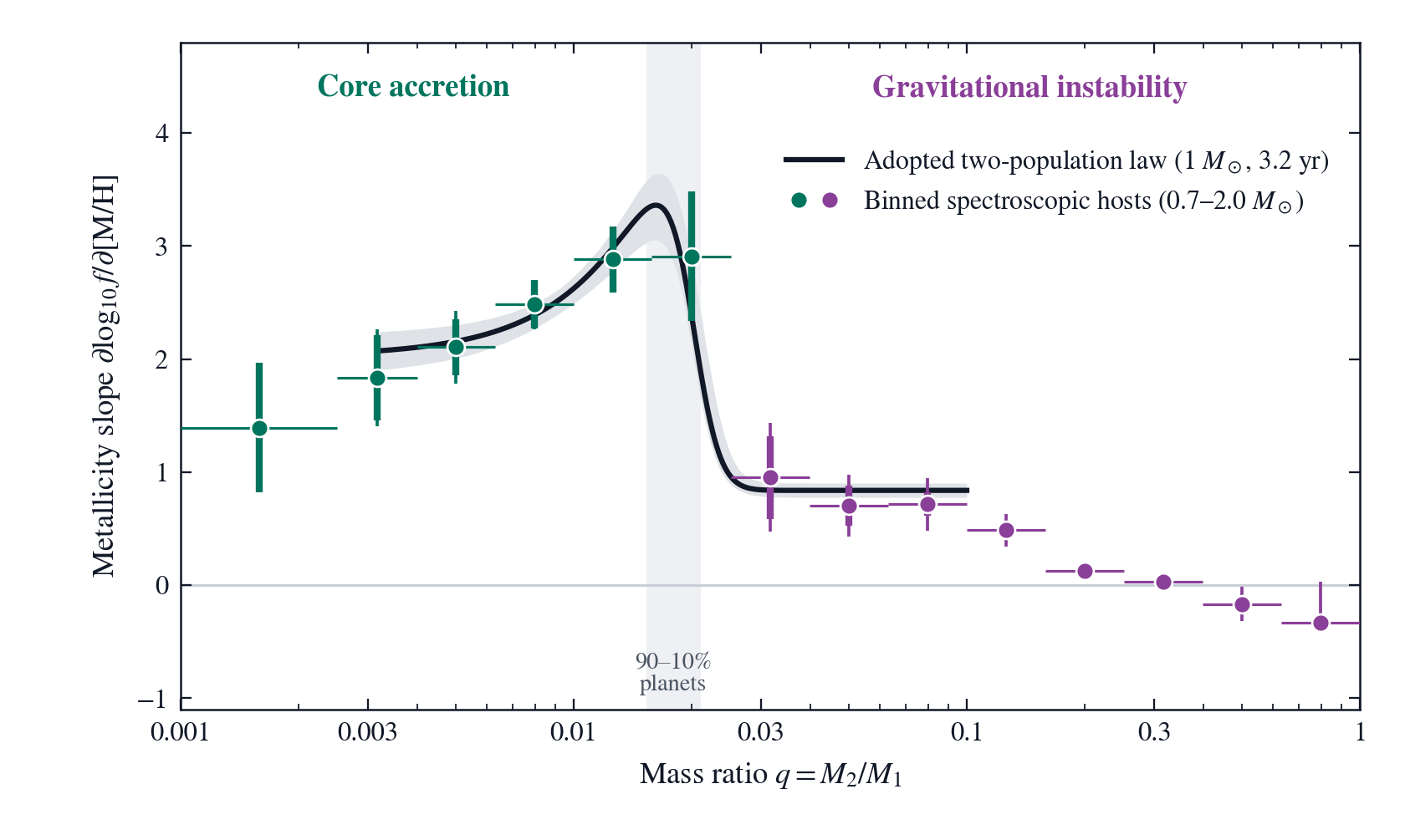}
\caption{\textbf{Metallicity dependence of companion occurrence across mass ratio from giant planets to equal-mass binaries.} Mean metallicity slope over $-0.45<[\mathrm{M/H}]<+0.45$ and $0.5$--$10$ yr for $0.7$--$2.0\,M_\odot$ spectroscopic hosts. Points show slopes fitted in mass-ratio bins. At $q>0.63$ the point combines three bins using their joint covariance. Thick bars show statistical uncertainties. Below $q\simeq0.4$, thin bars include the host-metallicity systematic estimated from the independent spectral checks. Above this boundary they span the statistical and calibration intervals of the labelled-host and LAMOST fits over the same metallicity range, using common weights for the combined bin. The black curve gives the effective single metallicity exponent of the 0.5--10 yr global fit at $1\,M_\odot$ and $P_0=\sqrt{10}$ yr over $10^{-2.5}<q<0.10$, weighted by spectroscopic exposure in metallicity. The grey band around the curve propagates the joint fit covariance (68\%). The vertical band gives the 90\%--10\% planet-fraction interval at solar metallicity.}
\label{fig:4}
\end{figure}

We model the desert as the crossover of two declining populations (e.g., \cite{reggiani_frequency_2016, meyer_gas_2025}): a planetary population ($q\lesssim0.02$) and the low-mass tail of the stellar-binary population ($q\gtrsim0.02$; Figure~\ref{fig:2}b).
While previous works have speculated that the desert upper edge marks the onset of a population of companions formed via disc fragmentation (e.g., \cite{duchene_low-mass_2023,zhang_brown-dwarf_2025}), the mass-ratio distribution alone, between the desert and the twin-binary excess, does not exhibit obvious sub-structures indicative of a distinct disc-fragmentation population, although there appears to be some regime change in the host metallicity ($q\simeq0.1$--0.2; Figure~\ref{fig:4}).

To precisely quantify the desert shape, we model the companion distribution across the mass-ratio desert ($10^{-2.5}<q<0.1$) as the sum of two parametric components,
\begin{equation}
\label{eq:decomp}
\begin{aligned}
f(q,e,P\mid M_1,[\mathrm{M/H}])
&= f_p(q,P\mid M_1,[\mathrm{M/H}])\,p_p(e\mid q) \\
&\quad + f_b(q,P\mid M_1,[\mathrm{M/H}])\,p_b(e),
\end{aligned}
\end{equation}
where $f_p$ and $f_b$ are the occurrence rate densities of the planetary and stellar-binary populations, respectively, integrated over eccentricity and expressed per star, per dex in $q$, and per dex in $P$.
The functions $p_p(e\mid q)$ and $p_b(e)$ are their normalized eccentricity distributions (\nameref{sec:methods}).
At fixed host mass, metallicity, and orbital period, the planetary component is characterized as a function of $q$ by a plateau of giant planets followed by a cutoff of the form
\begin{equation}
\label{eq:fp}
    f_p = A\,\exp\!\left[-\left(\frac{q}{q_c}\right)^{\beta}\right],
\end{equation}
where $A$ is the plateau amplitude, $q_c$ is the mass ratio at which the density falls to $1/\mathrm{e}$ of its plateau value, and $\beta$ determines the steepness of the decline.
The stellar-binary tail is characterized by
\begin{equation}
\label{eq:fb}
    f_b = B\,q^\gamma\,\exp\!\left(-\frac{q_t}{q}\right),
\end{equation}
where $B$ is the normalization, $\gamma$ is the power-law slope, and $q_t$ is the characteristic mass ratio of the low-mass taper.
In both components, the parameters may depend on $M_1$, $[\mathrm{M/H}]$, and $P$ (\nameref{sec:methods}).

As an initial exploratory fit, we jointly fit the two-component model with independent normalizations $A$, cutoff mass ratios $q_c$, and steepness parameters $\beta$ in the five host-mass bins shown in Figure~\ref{fig:2}c--g.
To control for confounding factors, these bins are also restricted to a central range of host metallicity ($-0.45 < [\mathrm{M/H}] < +0.45$) and orbital period ($0.5\text{--}10\,\mathrm{yr}$).
Outside the domain of the parametric fit, we simultaneously fit independent, piecewise-constant occurrence rates in bins of host mass, metallicity, mass ratio, and orbital period (\nameref{sec:methods}).
The cutoff mass ratio remains steady near $q_c\simeq0.01$ across bins of host masses ($0.5$--$2.0\,M_\odot$; Figure~\ref{fig:2}c--g), suggesting it to be a physical invariant.
Furthermore, the cutoff strength is favoured to be substantially steeper than exponential ($\beta=1$).

We perform similar exploratory fits across different partitions in the host mass, metallicity, and orbital period in order to systematically explore how the normalization ($A$) and cutoff mass ratio ($q_c$) may depend on these physical quantities.
The cutoff mass ratio is remarkably stable with respect to the host mass and orbital period, with a modest but statistically significant rise with host star metallicity (Figure~\ref{fig:3}d--f).
The normalization increases with host mass, orbital period, and most prominently, host metallicity (Figure~\ref{fig:3}a--c).
The dependence on host mass weakens with increasing metallicity and vice versa.

Motivated by these findings, we searched for a compact parametric description of both the planetary and stellar-binary components, over host masses $0.5<M_1/M_\odot<2.0$, metallicities $-0.45<[\mathrm{M/H}]<+0.45$, orbital periods $0.5<P/\mathrm{yr}<10$, and mass ratios $10^{-2.5}<q<0.1$.
We allowed linear or piecewise-linear dependences of \{$\log_{10}A$, $\log_{10}q_c$, $\beta$\} and \{$\log_{10}B$, $\gamma$, $\log_{10}q_t$\} on \{$\log_{10}M_1$, $[\mathrm{M/H}]$, $\log_{10}P$\}, together with pairwise cross-terms and curvature terms (\nameref{sec:methods}).
We required an improvement of $2\Delta\ln\mathcal{L}\ge9$ per added coefficient (Extended Data Fig.~\ref{fig:5}a,b).
We adopt a planetary occurrence law with eight parameters (Table~\ref{tab:1}; the corresponding binary law is given in Extended Data Table~\ref{tab:2} and illustrated in Extended Data Fig.~\ref{fig:7}), where $A$ depends on all three physical quantities plus a cross-term between host mass and metallicity, $q_c$ depends only on metallicity, and $\beta$ is independent of the three quantities.

The strong rise of the normalization with host metallicity is consistent with previous findings \cite{fischer_planet-metallicity_2005,johnson_giant_2010} and with core-accretion planet formation.
Except at the highest metallicities ($[\mathrm{M/H}]\simeq+0.35$, where the trend flattens; Figure~\ref{fig:3}a), the normalization also rises with host mass.
Previous studies have found the giant-planet occurrence rate to rise with host mass (e.g., \cite{johnson_giant_2010}).
However, the exoplanet mass function or integrated giant-planet occurrence defined with limits in physical mass should not be directly compared with the mass-ratio function.
Note that $13\,\mj$ falls at different positions relative to the planetary cutoff and mass-ratio desert across host masses (Figure~\ref{fig:2}c--g).
In this context, the decreased planet occurrence rate for lower-mass hosts (Figure~\ref{fig:2}c) can be partially attributed to the $13\,\mj$ upper threshold sampling well into the mass-ratio desert.

As a consequence of the rise of the cutoff mass ratio ($q_c$) with host metallicity, the metallicity exponent also increases with mass ratio within the planetary population, before dropping abruptly across the crossover mass ratio (Figure~\ref{fig:4}).
One possible interpretation is that the greater abundance of solids in metal-rich discs allows planetary cores to assemble and reach pebble isolation mass earlier, leaving more time for gas accretion before disc dispersal \cite{mordasini_extrasolar_2012,bitsch_formation_2019,savvidou_how_2023}.
Interestingly, the preference for metal-rich host stars persists on the other side of the desert up to $q\sim0.1$--0.2.
A plausible explanation under the scenario of formation by gravitational instability is that higher dust opacities in metal-rich discs may slow cooling in optically thick gas \cite{cai_effects_2006} and thereby limit subsequent accretion \cite{carter_metallicity_2026}, leaving a larger fraction of companions at intermediate mass ratios of $q\simeq$ 0.02--0.2.

The significance of the cutoff as steeper than exponential ($\beta>1$, Extended Data Fig.~\ref{fig:6}a,b) is established via simulation-based likelihood-ratio tests (\nameref{sec:methods}).
We performed 16,384 mock-survey analyses over 0.2--10 yr ($-0.45<[\mathrm{M/H}]<+0.45$, $10^{-2.5}<q<0.10$) from end-to-end injection recoveries under the best-fitting exponential-cutoff ($\beta=1$) null model and applied the same likelihood-ratio test to each survey.
None of the 16,384 mock surveys favoured a super-exponential cutoff as strongly as the data, which gives a one-sided 95\% upper limit of $1.83\times10^{-4}$ on the false-alarm probability ($>3.56\sigma$, \nameref{sec:methods}).
However, the recovered cutoff strength is somewhat steeper than the value injected during the mock inference, which we attribute to an estimator bias and orbital-recovery errors in the epoch astrometry (\nameref{sec:methods}).
We perform end-to-end calibration and find the intrinsic steepness could be up to about 10\% lower (\nameref{sec:methods}).
As $\beta$ is not precisely measured and may be mildly overestimated, we adopt a fiducial steepness $\beta=2$ for our reference planetary population law (Table~\ref{tab:1}; see \nameref{sec:methods}).

Lastly, we find the orbital eccentricity distribution for the planetary population to vary systematically with mass ratio.
The fraction of planets with $e<0.2$ declines from $35^{+8}_{-8}\%$ at $q=10^{-2.5}$--$0.005$ to $10^{+3}_{-3}\%$ at $q=0.008$--$0.012$ (Extended Data Fig.~\ref{fig:5}c).
The trend over the full sample is inconsistent with a constant fraction at $5.8\sigma$ (\nameref{sec:methods}), in agreement with previous evidence for higher eccentricities among more massive giant planets \cite{bowler_gaia_2026,blunt}.

\section*{Discussion}
We caution that the statistical significance of $\beta>1$ should not be confused with an asymptotic super-exponential tail for the planetary population.
Rather, the rejection of an exponential cutoff ($\beta=1$) reflects the contrast between the gradual density change at $q<q_c$ and the abrupt decline at $q>q_c$, i.e., downward curvature $\mathrm{d}^2\ln f_p/\mathrm{d}q^2<0$ around $q_c$.
An asymptotic super-exponential tail instead requires $-\mathrm{d}\ln f_p/\mathrm{d}q$ to keep increasing well past the cutoff ($q\gg q_c$) rather than approaching a constant, which is difficult to test because the stellar-binary tail takes over around $q\simeq0.02$.
In particular, the data remain compatible with an exponential tail whose decay scale is shorter than the cutoff location, for example, a logistic cutoff $f_p\propto[1+\exp((q-q_0)/w)]^{-1}$ with $w<q_0$.

With this limitation in mind, a super-exponential tail is theoretically plausible if giant planets slow their own growth by opening deep gaps in their protoplanetary discs.
The fraction of young stars retaining discs declines approximately exponentially with age \cite{mamajek_initial_2009,fedele_timescale_2010}.
If planets grew at a constant rate until their discs dispersed, an exponential distribution of disc lifetimes \cite{adams_theoretical_2021} would produce an exponential decline in the fraction of planets reaching a given mass ratio at fixed host mass.
Therefore, a super-exponential cutoff would point to self-limiting accretion whose rate declines with increasing planet mass.
In the deep-gap regime, the planet depletes the gas in its vicinity, slowing accretion as the planet grows \cite{kanagawa_mass_2015,rosenthal_consumption_2020}.
Depending on the gas-capture prescription, the cumulative disc gas supply (relative to stellar mass) required to reach mass ratio $q$ scales super-linearly as $q^{5/3}\text{--}q^{7/3}$ \cite{tanigawa_final_2016,choksi_maximum_2023,chachan_mapping_2026}.
If the available gas supply scales with disc lifetime, the fraction of discs capable of growing a planet beyond $q$ declines as $\exp[-(q/q_c)^{\beta}]$ with $\beta=5/3\text{--}7/3$, consistent with the inferred steepness.

The present analysis provides decisive evidence that the brown dwarf desert is better described as a feature in the mass ratio rather than the physical mass.
In particular, the hypothesis that the cutoff location is constant in physical mass ($q_c\propto M_1^{-1}$) is rejected at 6.4--$7.5\sigma$ (\nameref{sec:methods}).
However, it is important to recognize that the desert is a \textit{consequence} of the steep planetary cutoff at $q_c\sim0.01$ intersecting the low-mass tail of the stellar-binary population, and not a physical invariant in itself.
The location and span of the desert depend on the relative normalization between the planetary population and the binary lower-mass tail.

For example, the desert boundaries appear to be at higher mass ratios in the microlensing analysis \cite{zhang_brown-dwarf_2025}, which may be at least partially explained by the fact that the microlensing host stars in the Galactic bulge are preferentially metal-rich, leading to a higher planetary normalization and cutoff location.
Moreover, their $\sim$2\% truncation mass ratio is reported under a different parametric form of a truncated power law.
Refitting their microlensing sample with Equation~\ref{eq:fp} at fixed $\beta=2$ yields $q_c=1.35^{+0.25}_{-0.17}\%$, whereas the cutoff strength itself ($\beta$) is only weakly constrained.
The contribution from giant planets around white dwarfs in microlensing samples \cite{blackman_jovian_2021,zhang_earth-mass_2024} may serve to inflate $q_c$ and reduce $\beta$.
Overall, the planetary side of the desert shape from microlensing is consistent with the present analysis.

\begin{figure}[p]
\centering
\includegraphics[width=.95\textwidth]{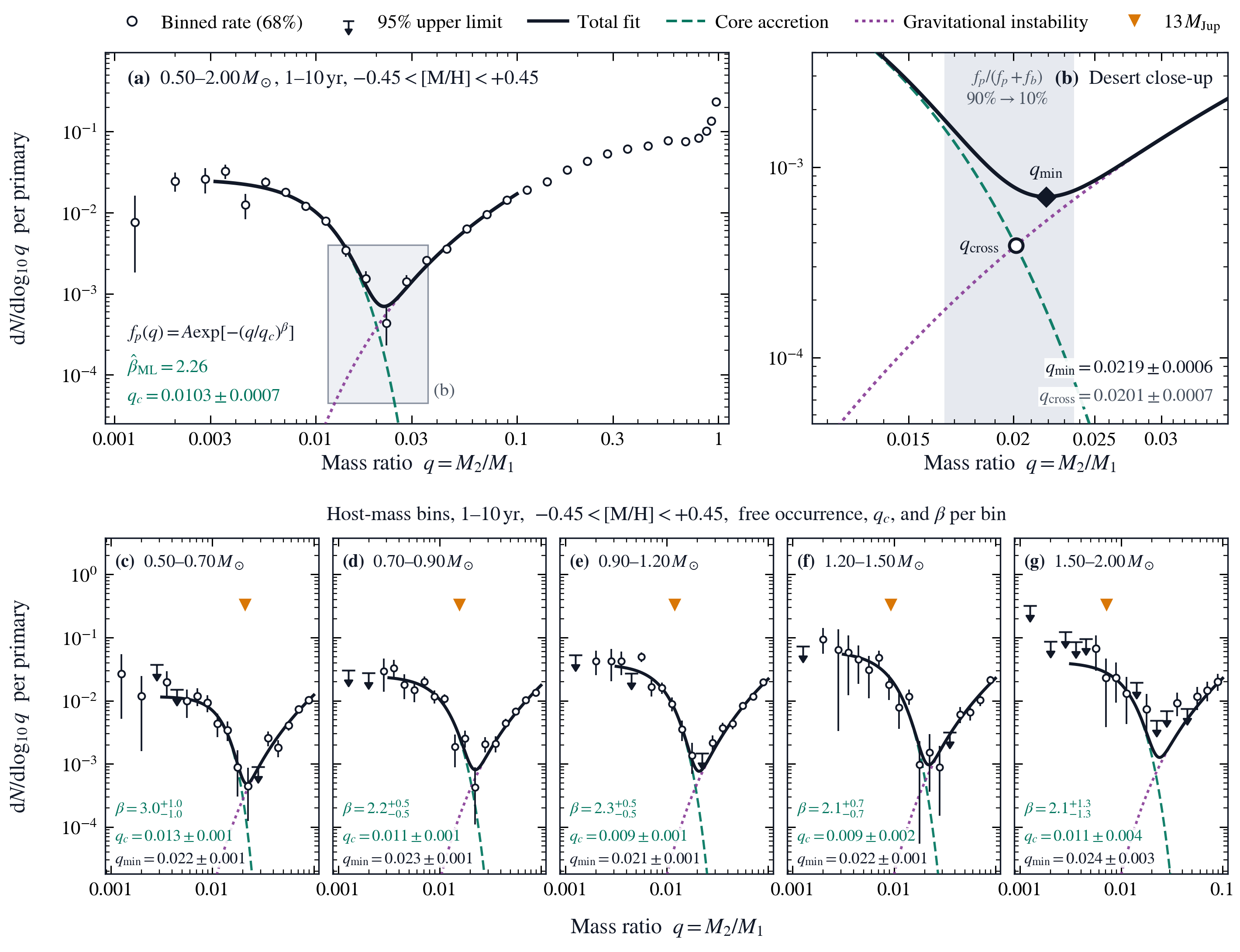}
\caption{\textbf{The companion mass-ratio distribution from giant planets to equal-mass binaries.} \textbf{a}, Primary-averaged occurrence per dex in mass ratio for $0.50$--$2.00\,M_\odot$ hosts with $-0.45<[\mathrm{M/H}]<+0.45$ and periods of $1$--$10$ yr. Open circles show binned maximum-likelihood rates with 68\% profile intervals. Downward arrows denote 95\% upper limits. The solid curve gives the two-component fit over $10^{-2.5}<q<0.10$, averaged over the host distribution and uniformly in $\log P$. Dashed green and dotted purple lines show the planetary and stellar-binary components, interpreted as arising predominantly from core accretion and gravitational instability, respectively. Rates outside the law domain are independently fitted. \textbf{b}, Close-up of the shaded interval in \textbf{a}. The equal-density crossover ($q_{\rm cross}=0.02013\pm0.00075$) and occurrence minimum ($q_{\min}=0.0219\pm0.0006$) are marked by a circle and diamond. The shaded band spans the decline in the planet fraction $f_p/(f_p+f_b)$ from 90\% to 10\%. \textbf{c}--\textbf{g}, Distributions in five host-mass bins, with independent fitted plateau amplitudes, cutoff mass ratios and steepnesses. Orange triangles mark $13\,M_{\rm J}$ at the geometric mass centre of each bin.}
\label{fig:2}
\end{figure}

\begin{figure}[p]
\centering
\includegraphics[width=.95\textwidth]{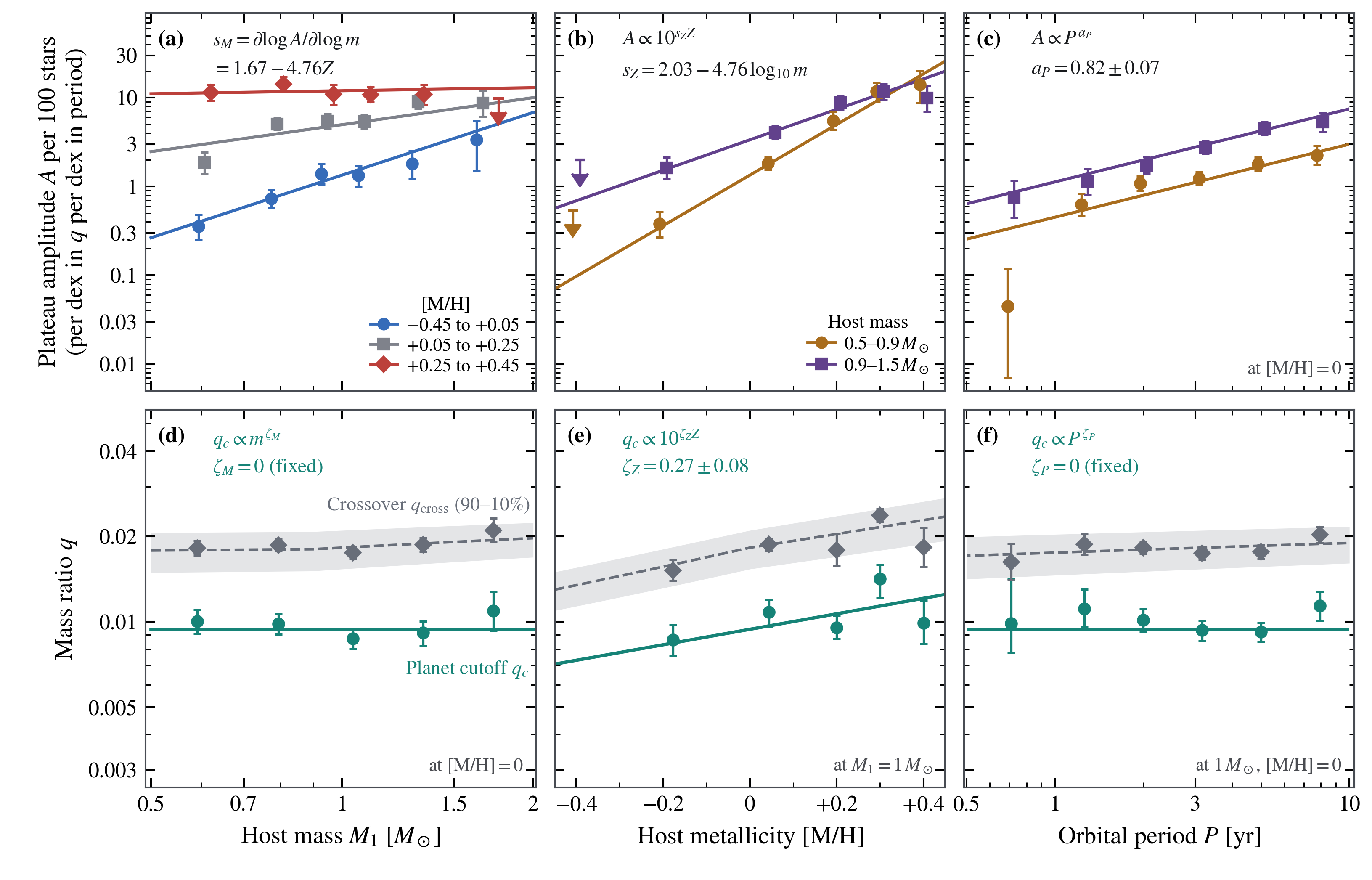}
\caption{\textbf{Scaling of the giant-planet plateau amplitude, cutoff mass ratio, and equal-density crossover with host mass, metallicity, and orbital period.} Curves in all six panels show one global joint maximum-likelihood fit over $0.50<M_1/M_\odot<2.00$, $-0.45<[\mathrm{M/H}]<+0.45$, $0.5<P/\mathrm{yr}<10$, and $10^{-2.5}<q<0.1$. Points come from six separate joint fits, one per panel: all bins within a panel are fitted simultaneously, with a common cutoff steepness $\beta$ refitted for each panel.
\textbf{a}--\textbf{c}, Plateau amplitude $A$ per 100 stars, per dex in $q$ and per dex in $P$. Each bin has its own fitted amplitude, while the cutoff follows the shared relation $q_c=q_{c,0}10^{\zeta_Z[\mathrm{M/H}]}$, with $q_{c,0}$ and $\zeta_Z$ refitted for each panel and no cutoff dependence on host mass or period. Bars show 68\% profile-likelihood intervals and arrows show 95\% upper limits. Panel \textbf{a} shows host mass in three metallicity intervals. Panel \textbf{b} shows six metallicity bins in each of two host-mass ranges. Amplitudes in \textbf{a} and \textbf{b} are averaged over $1$--$10$ yr uniformly in $\log P$. Panels \textbf{c} and \textbf{f} start with the $0.5$--$1$ yr bin. Panel \textbf{c} shows orbital period at solar metallicity for the same mass ranges as \textbf{b}. The global curves include a mass--metallicity interaction; $m=M_1/M_\odot$ and $Z=[\mathrm{M/H}]$.
The mass-ratio distributions for individual bins are shown in Extended Data Fig.~\ref{fig:8} (\textbf{a}), Extended Data Fig.~\ref{fig:9} (\textbf{b}) and Extended Data Fig.~\ref{fig:10} (\textbf{c}).
\textbf{d}--\textbf{f}, Both amplitude and cutoff are fitted separately in each bin, retaining a common $\beta$ within each panel. Green circles show the fitted cutoff $q_c$; grey diamonds show the equal-density crossover $q_{\mathrm{cross}}$, derived from the same fitted planetary and stellar-binary components where $f_p=f_b$. Bars show 68\% intervals. Solid and dashed curves give the global cutoff and crossover. Grey shading spans the decline in planet fraction from 90\% to 10\%. The lowest-metallicity bin in \textbf{e} has an open cutoff interval and is omitted. Quantities not varied along the horizontal axis are evaluated at $M_1=M_\odot$, $[\mathrm{M/H}]=0$, and $P=\sqrt{10}$ yr, where the global fit gives $q_c=0.00941$ and $q_{\mathrm{cross}}=0.0183$.}
\label{fig:3}
\end{figure}

Due to the steeper cutoff on the planetary side, the crossover mass ratio, defined as the point of equal density for the two populations (Figure~\ref{fig:2}b), is slightly lower than the desert minimum.
This crossover mass ratio serves as a practical discriminant between formation through core accretion and gravitational instability.
As $q_{\mathrm{cross}}$ is consistent with invariance to host mass and orbital period (Figure~\ref{fig:3}d,f), the crossover location is well approximated in two dimensions by mass ratio and host metallicity alone,
\begin{equation}
\label{eq:qcross}
    q_{\mathrm{cross}} = 0.0183^{+0.0012}_{-0.0006}\times 10^{(0.29\pm0.05)\,[\mathrm{M/H}]},
\end{equation}
shifting from $q_{\mathrm{cross}}\simeq0.015$ at $[\mathrm{M/H}]=-0.3$ to $0.018$ at solar metallicity and $0.022$ at $[\mathrm{M/H}]=+0.3$, with a narrow $\sim0.14$\,dex (90\%--10\%) transition window throughout (Figure~\ref{fig:2}b; Figure~\ref{fig:3}e).
These results support $q\lesssim0.02$ as part of a formation-based definition of an exoplanet, as previously proposed by \textcite{zhang_brown-dwarf_2025}.

\clearpage
\begin{figure}[p]
\centering
\includegraphics[width=.95\textwidth]{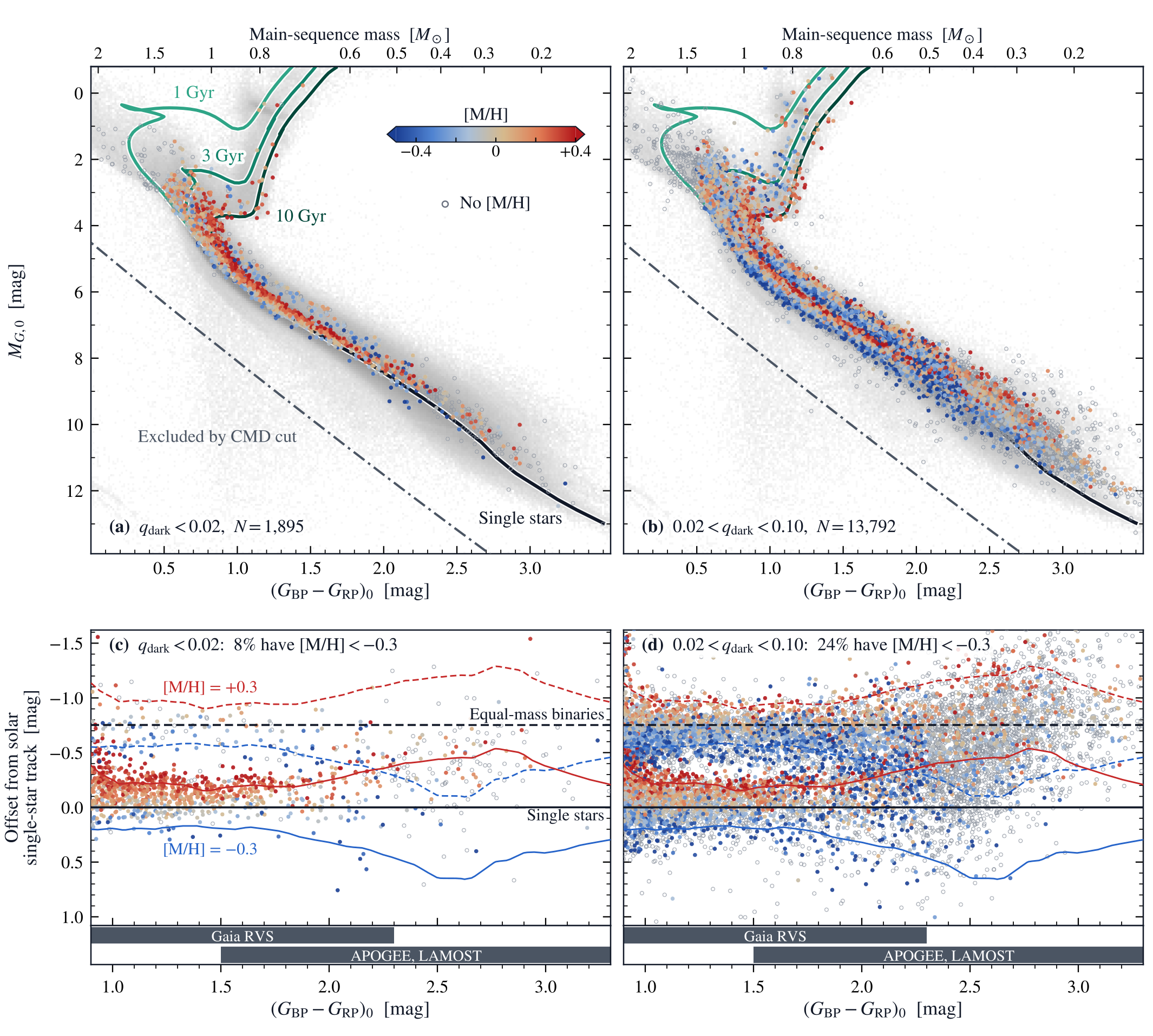}
\caption{\textbf{Photometric and spectroscopic separation of planetary companions from near-equal-mass binaries in Gaia DR4.} \textbf{a}, \textbf{b}, Dereddened colour--magnitude diagrams of vetted single-companion sources grouped by the 80th percentile of the mass ratio inferred for a dark companion, $q_{\mathrm{dark},80}<0.02$ ($N=1,895$; \textbf{a}) and $0.02<q_{\mathrm{dark},80}<0.10$ ($N=13,792$; \textbf{b}), overplotted on the 2,066,393-star parent catalogue (grey density). Points are coloured by calibrated spectroscopic metallicity $[\mathrm{M/H}]$ (open circles lack spectroscopic $[\mathrm{M/H}]$). The dot-dashed line marks the parent-catalogue selection boundary $M_{\mathrm{BP},0}\le4.5+4(G_{\mathrm{BP}}-G_{\mathrm{RP}})_0$ (stars below the line are excluded); solid curves show solar-metallicity PARSEC isochrones \cite{bressan_parsec_2012,chen_improving_2014} (1, 3 and 10\,Gyr) and the 5\,Gyr single-star locus. \textbf{c}, \textbf{d}, Main-sequence sources ($0.90<(G_{\mathrm{BP}}-G_{\mathrm{RP}})_0<3.30$) flattened relative to the 5\,Gyr solar single-star track, showing single-star (solid) and equal-mass binary ($-0.75$\,mag; dashed) tracks at $[\mathrm{M/H}]=0$ (black), $+0.3$ (red) and $-0.3$ (blue). Horizontal bars indicate colour ranges covered by Gaia RVS, APOGEE and LAMOST. Among main-sequence sources with spectroscopic metallicities, 8\% in \textbf{c} and 24\% in \textbf{d} have $[\mathrm{M/H}]<-0.3$.}
\label{fig:1}
\end{figure}

\begin{table}[p]
\centering
\caption{\textbf{Giant-planet population law.}}
\label{tab:1}

\small
\begin{tabular}{@{}lccl@{}}
\hline\hline
Parameter & $\beta$ free & $\beta=2$ fixed & Definition \\
\hline
\multicolumn{4}{@{}l}{\textit{Planetary occurrence density, $f_p$}} \\
$A_0$ & $2.26^{+0.36}_{-0.28}\%$ & $2.53^{+0.25}_{-0.23}\%$ & Plateau amplitude at $M_1=1\,M_\odot$, $[\mathrm{M/H}]=0$, $P_0=10^{0.5}\,\mathrm{yr}$ \\
$q_{c,0}$ & $0.94\pm0.07\%$ & $0.88\pm0.04\%$ & Cutoff mass ratio at $[\mathrm{M/H}]=0$ \\
$\beta$ & $2.22^{+0.30}_{-0.27}$ & $2$ & Cutoff steepness (bias-corrected; $\hat{\beta}_{\mathrm{ML}}=2.261$) \\
$a_M$ & $1.67\pm0.19$ & $1.67\pm0.19$ & Host-mass exponent of $A$ at $M_1=1\,M_\odot$, $[\mathrm{M/H}]=0$ \\
$a_Z$ & $2.03\pm0.18$ & $2.01\pm0.19$ & Metallicity exponent of $A$ at $M_1=1\,M_\odot$ \\
$a_P$ & $0.82\pm0.07$ & $0.82\pm0.07$ & Orbital-period exponent of $A$ \\
$a_{MZ}$ & $-4.76^{+0.91}_{-0.90}$ & $-4.78^{+0.91}_{-0.90}$ & Host-mass--metallicity cross-term in $\log_{10}A$ \\
$\zeta_Z$ & $0.27\pm0.08$ & $0.28\pm0.09$ & Metallicity exponent of the cutoff mass ratio $q_c$ \\
\hline
\multicolumn{4}{@{}l}{\textit{Planetary eccentricity density, $p_p(e\mid q)$}} \\
$\mu_0$ & $-0.31\pm0.07$ & --- & $\mathrm{logit}\,\mu$ at $q=0.006$ \\
$\mu_1$ & $1.26\pm0.31$ & --- & Slope of $\mathrm{logit}\,\mu$ per dex in $q$ \\
$\lambda_0$ & $1.25^{+0.18}_{-0.19}$ & --- & $\ln\kappa$ at $q=0.006$ \\
$\lambda_1$ & $1.51^{+0.82}_{-0.80}$ & --- & Slope of $\ln\kappa$ per dex in $q$ \\
\hline
\end{tabular}
\par\vspace{6pt}
\begin{minipage}{0.96\columnwidth}\footnotesize
The planetary occurrence rate density per star, per dex in $q$ and per dex in $P$ is
\begin{align*}
f_p(q,P\mid M_1,[\mathrm{M/H}]) &= A\,\exp\!\left[-\left(\frac{q}{q_c}\right)^{\beta}\right], \qquad \log_{10}\!\left(\frac{q_c}{q_{c,0}}\right) = \zeta_Z\,[\mathrm{M/H}], \\
\log_{10}\!\left(\frac{A}{A_0}\right) &= a_M\log_{10}\!\left(\frac{M_1}{M_\odot}\right) + a_Z[\mathrm{M/H}] + a_P\log_{10}\!\left(\frac{P}{P_0}\right) \\
&\quad + a_{MZ}[\mathrm{M/H}]\log_{10}\!\left(\frac{M_1}{M_\odot}\right),
\end{align*}
with $P_0=10^{0.5}\,\mathrm{yr}\simeq3.16\,\mathrm{yr}$. The amplitude $A_0$ is reported in percent (companions per 100 stars per dex in $q$ and per dex in $P$). The fit covers $0.50<M_1/M_\odot<2.00$, $-0.45<[\mathrm{M/H}]<+0.45$, $0.5<P/\mathrm{yr}<10$, and $10^{-2.5}<q<0.10$. The $\beta$-free column uses the adopted joint fit and its 68\% profile-likelihood intervals (\nameref{sec:methods}). The $\beta=2$ column gives the separate fixed-steepness fit and its 68\% profile intervals. In that comparison, $\beta$ was held at 2 and all other parameters were refitted because the fitted $\beta$ is biased upwards (\nameref{sec:methods}) and covaries with $A_0$ and $q_{c,0}$; this lowers $2\ln\mathcal{L}$ by $0.9$. For $\beta$, the maximum-likelihood value ($2.261$) is reduced by its analytical finite-sample bias ($0.039$).
\par The eccentricity estimates are from the $\beta$-free fit. The density $p_p(e\mid q)$ is a Beta distribution with shape parameters $\mu\kappa$ and $(1-\mu)\kappa$, truncated to $0<e<0.95$, with
\[
\mathrm{logit}\,\mu(q)=\mu_0+\mu_1\log_{10}(q/0.006), \qquad
\ln\kappa(q)=\lambda_0+\lambda_1\log_{10}(q/0.006).
\]
\end{minipage}
\end{table}

\clearpage
\renewcommand{\figurename}{Extended Data Fig.}
\setcounter{figure}{0}
\renewcommand{\theHfigure}{ED\arabic{figure}}
\renewcommand{\tablename}{Extended Data Table}
\setcounter{table}{0}
\renewcommand{\theHtable}{ED\arabic{table}}
\begin{figure}[p]
\centering
\includegraphics[width=.95\textwidth]{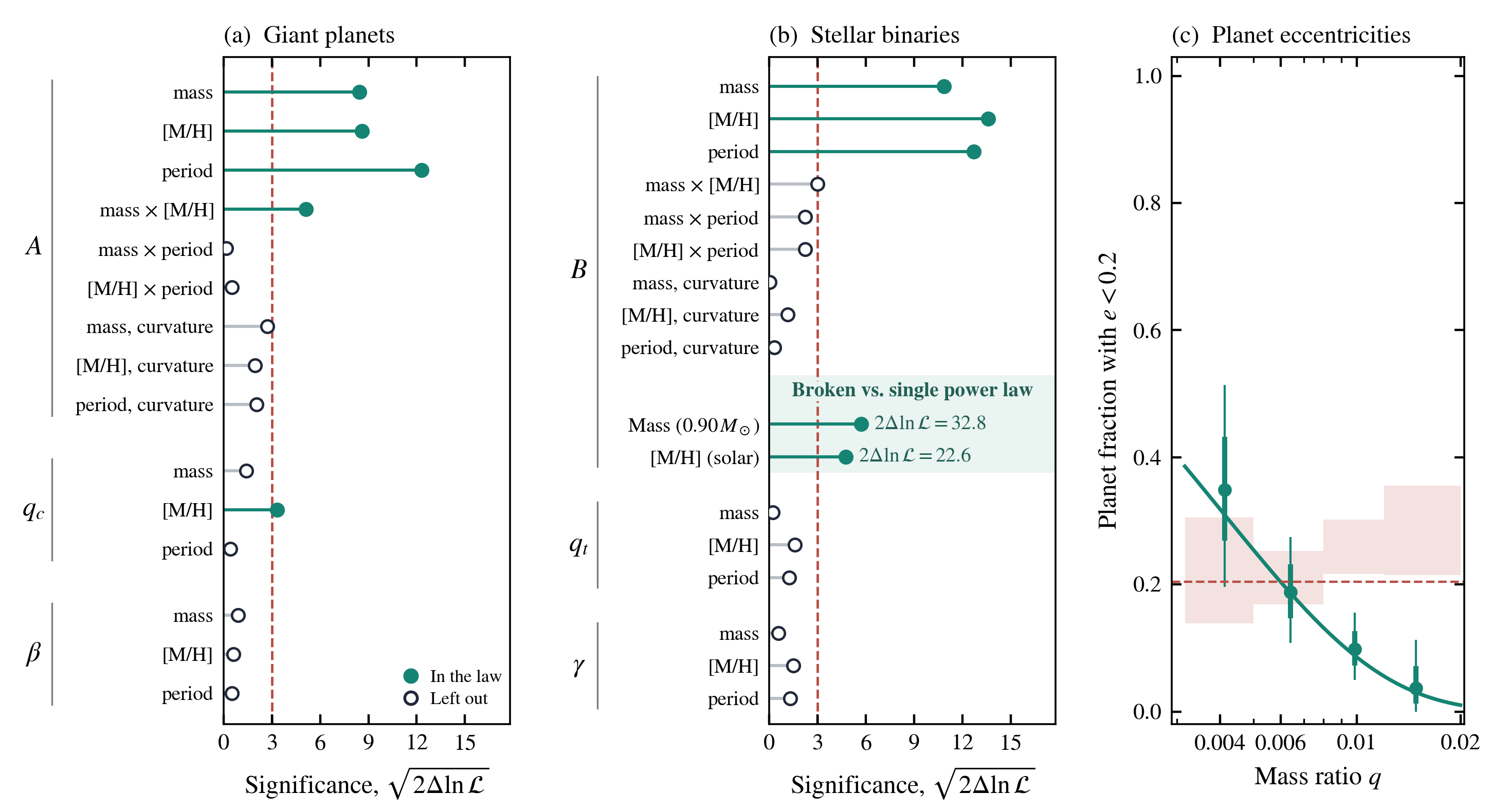}
\caption{\textbf{Selection of the population laws and eccentricity dependence.} \textbf{a}, \textbf{b}, Significance of each candidate term of the giant-planet law (\textbf{a}) and the stellar-binary law (\textbf{b}), refitting all other parameters. Filled circles, terms in the adopted laws, with the loss in $2\Delta\ln\mathcal{L}$ when each is left out. Open circles, terms left out, with the gain when each is added. The dashed line marks the nominal $3\sigma$ threshold ($2\Delta\ln\mathcal{L}=9$). The open binary mass--metallicity point gives $2\Delta\ln\mathcal{L}=9.04$ ($4.06$ on spectroscopic hosts alone); this term is omitted from the adopted law. The two planetary main effects required by the mass--metallicity interaction use their separate omission tests. \textbf{c}, Fraction of giant planets with $e<0.2$ in mass-ratio bins (68\% thick and 95\% thin profile widths from the separate bin fits) and the adopted $p_p(e\mid q)$ model (solid curve), compared with the injected fraction (dashed red line) and recovered 68\% band (shaded red) for 192 end-to-end mock surveys over 0.5--10 yr with $q$-independent eccentricity ($-0.45<[\mathrm{M/H}]<+0.45$, $10^{-2.5}<q<0.10$).}
\label{fig:5}
\end{figure}

\begin{figure}[p]
\centering
\includegraphics[width=.95\textwidth]{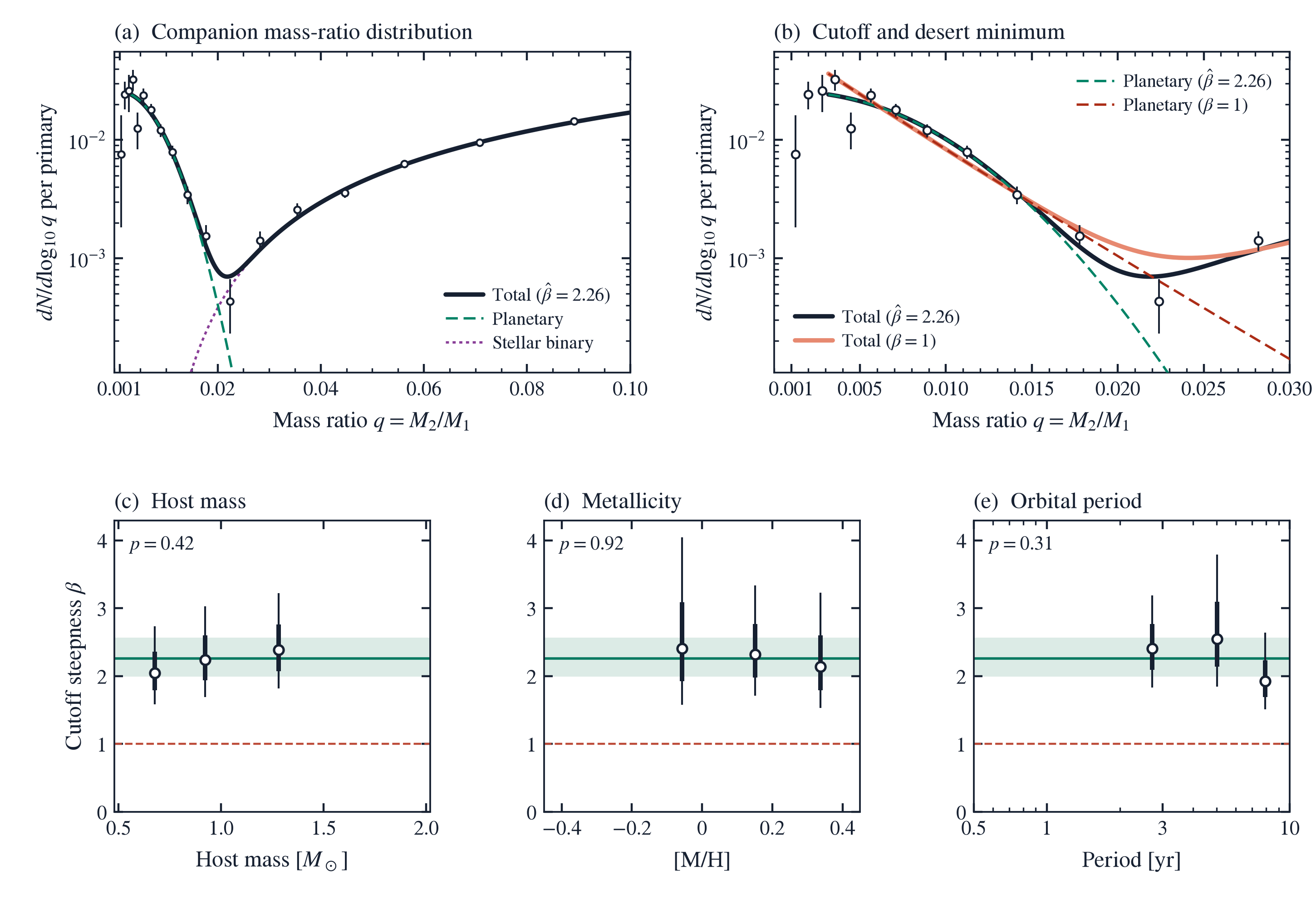}
\caption{\textbf{The super-exponential cutoff across host properties and orbital period.}
\textbf{a,b}, Companion occurrence per dex in mass ratio on a linear $q$ axis, with a close-up in \textbf{b}.
Open circles show binned maximum-likelihood rates and 68\% profile intervals for $0.5$--$2.0\,M_\odot$ hosts with $-0.45<[\mathrm{M/H}]<+0.45$ and periods of 1--10 yr.
Thick solid curves show total occurrence and thin dashed curves show the planetary component.
The best-fitting total and planetary component are black and green ($\hat{\beta}=2.26$), with the stellar-binary component dotted purple in \textbf{a}.
Red curves show the exponential model ($\beta=1$), with all other free parameters refitted.
Its planetary component is nearly straight on these axes.
\textbf{c--e}, Cutoff steepness $\beta$ fitted separately in equal-planet-count terciles of host mass, metallicity and orbital period over 0.5--10 yr.
Bars show 68\% (thick) and 95\% (thin) profile intervals.
Green lines and bands show the global maximum-likelihood estimate and its 68\% interval, and dashed red lines mark $\beta=1$.
Annotated $p$-values test a common $\beta$ across terciles.}
\label{fig:6}
\end{figure}

\begin{figure}[p]
\centering
\includegraphics[width=.95\textwidth]{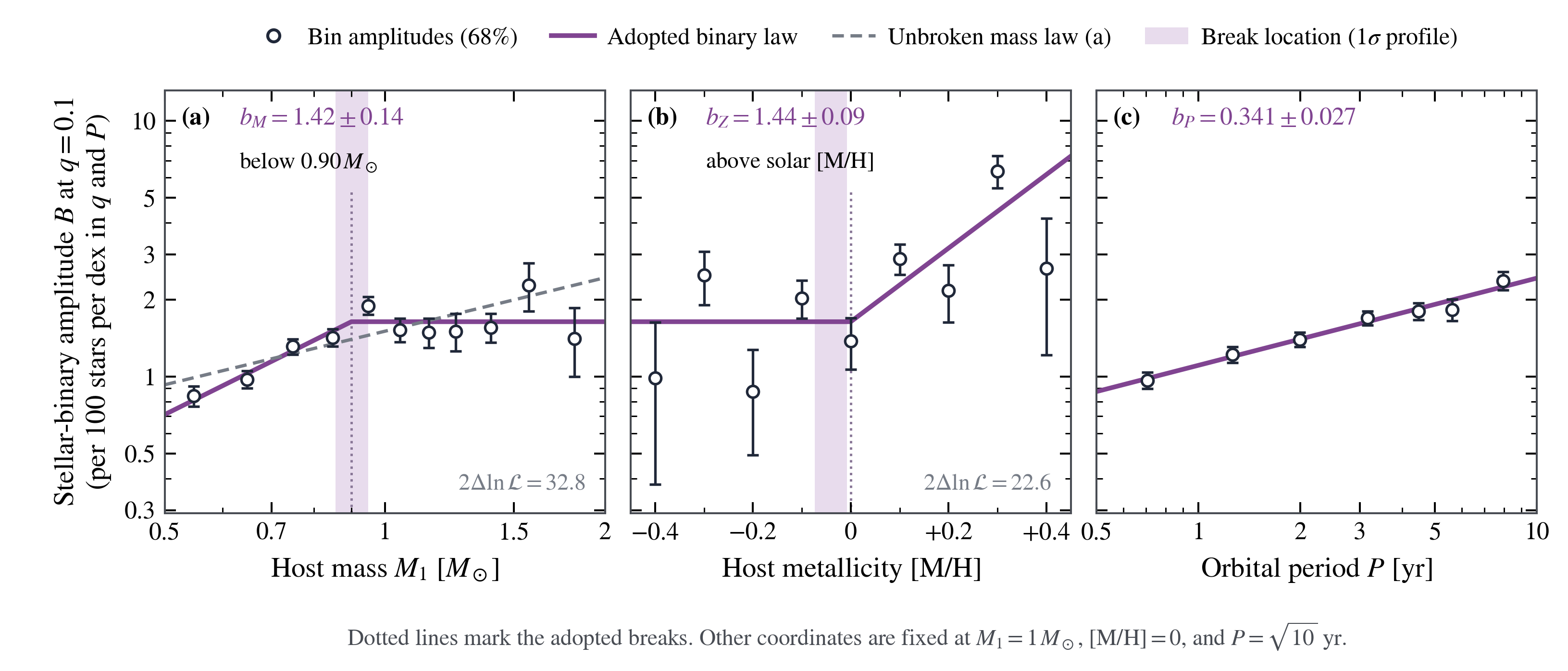}
\caption{\textbf{Host-mass, metallicity, and period dependence of the stellar-binary amplitude.}
The amplitude $B$ is the occurrence density at $q=0.1$, per 100 stars per dex in $q$ and per dex in $P$. Points show amplitudes fitted freely in bins of host mass (\textbf{a}), metallicity (\textbf{b}), or orbital period (\textbf{c}), with 68\% profile-likelihood intervals. The solid curves and the annotated exponents use the adopted binary law. The exponent uncertainties are 68\% profile-likelihood intervals with both breaks fixed. The amplitude rises with host mass up to $0.90\,M_\odot$ and then levels off, rises with metallicity above solar, and follows a single power law in period. In \textbf{a}, the dashed curve shows the single power law in host mass. Relative to a single power law along the plotted axis, the adopted breaks improve $2\ln\mathcal{L}$ by 32.8 in host mass (\textbf{a}) and 22.6 in metallicity (\textbf{b}), with the other break retained and all free parameters refitted. Vertical dotted lines mark the adopted break locations. Allowing both locations to vary gives $M_b=0.900\,M_\odot$ and $[\mathrm{M/H}]_b=-0.038$, with shaded $1\sigma$ profile intervals of $0.856$--$0.948\,M_\odot$ and $-0.073$ to $-0.008$ dex, respectively.}
\label{fig:7}
\end{figure}

\begin{figure}[p]
\centering
\includegraphics[width=.95\textwidth]{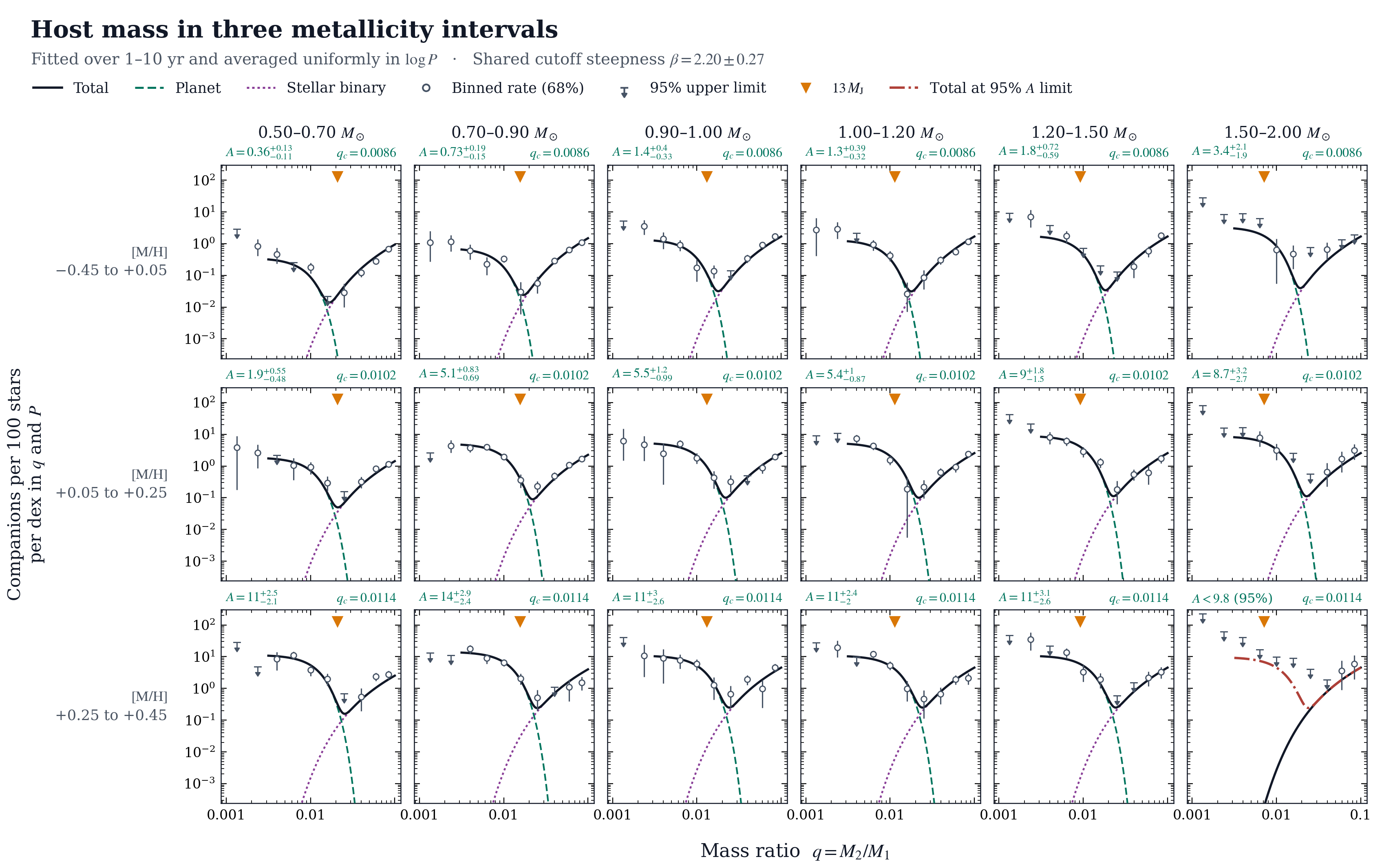}
\caption{\textbf{Companion mass-ratio distributions by host mass at three metallicities.}
Each cell corresponds to one plateau amplitude $A$ in Figure~\ref{fig:3}a. Columns span six host-mass bins and rows span three metallicity intervals. Rates are averaged uniformly in $\log P$ over 1--10 yr and expressed per 100 stars per dex in $q$ and in $P$. The solid curve gives the fitted total over $10^{-2.5}<q<0.1$. The dashed green and dotted purple curves show the planet and stellar-binary contributions. Each cell has its own $A$, with a shared cutoff steepness $\beta$ and a metallicity-dependent cutoff $q_c$. Open circles and bars give separately fitted rates in ten mass-ratio bins and their 68\% profile intervals. Downward arrows give one-sided 95\% upper limits. In the lower-right cell, the red dash-dotted curve shows the total with $A$ fixed at its 95\% upper limit and the remaining parameters refitted. Orange triangles mark $13\,M_{\rm J}$ at the geometric centre of each host-mass bin.}
\label{fig:8}
\end{figure}

\begin{figure}[p]
\centering
\includegraphics[width=.95\textwidth]{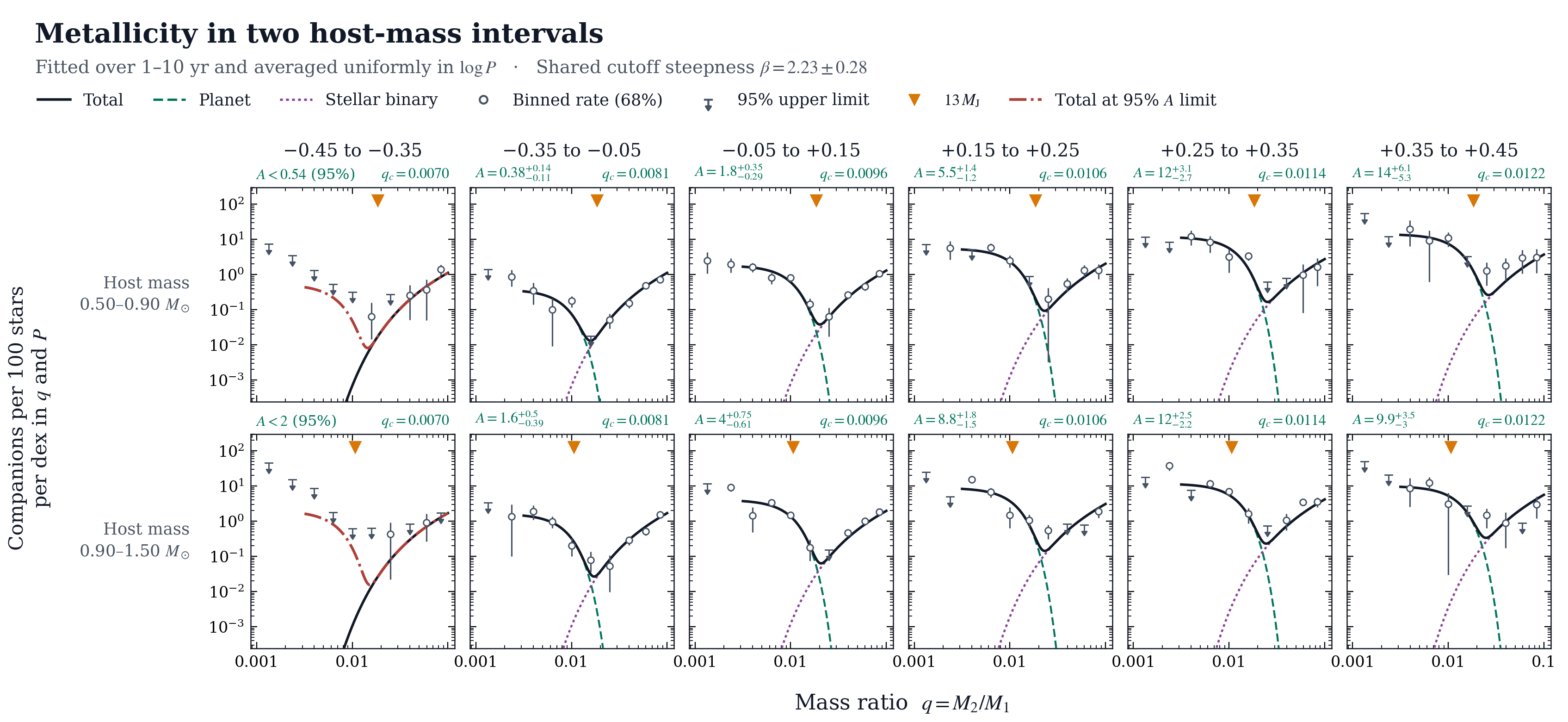}
\caption{\textbf{Companion mass-ratio distributions by metallicity in two host-mass ranges.}
Columns show the six metallicity bins in Figure~\ref{fig:3}b. Rows separate hosts of $0.50$--$0.90$ and $0.90$--$1.50\,M_\odot$. Rates are averaged uniformly in $\log P$ over 1--10 yr. The solid curve gives the fitted total, with the planet and stellar-binary contributions shown by the dashed green and dotted purple curves. Open circles show separately fitted rates in mass-ratio bins with 68\% profile intervals. Downward arrows give one-sided 95\% upper limits. In each row of the lowest-metallicity column, the red dash-dotted curve gives the total with the planet amplitude $A$ fixed at its 95\% upper limit and the remaining parameters refitted. Orange triangles mark $13\,M_{\rm J}$ at the geometric centre of each host-mass bin.}
\label{fig:9}
\end{figure}

\begin{figure}[p]
\centering
\includegraphics[width=.95\textwidth]{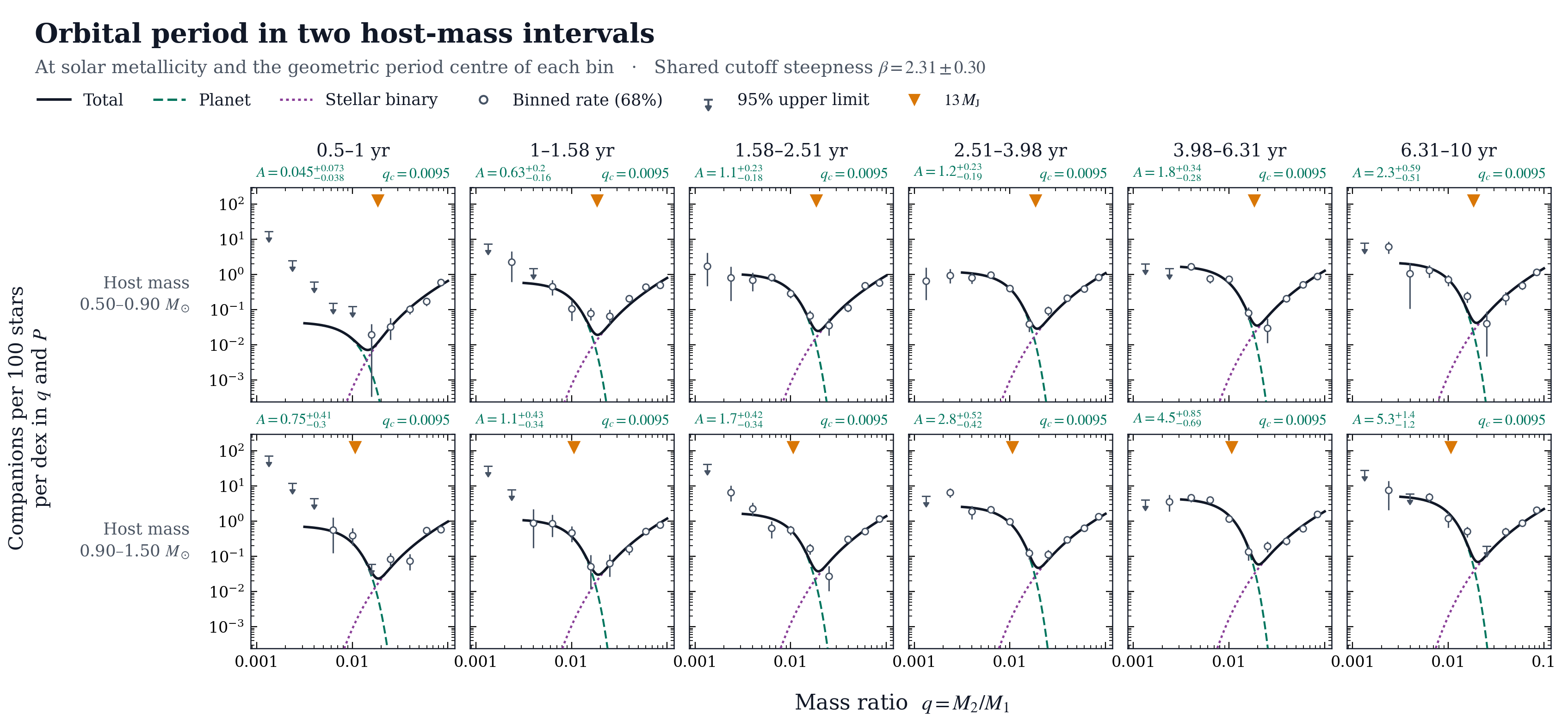}
\caption{\textbf{Companion mass-ratio distributions by orbital period at solar metallicity.}
Columns show the six period bins from 0.5 to 10 yr in Figure~\ref{fig:3}c. The first column shows the $0.5$--$1$ yr bin at the lower edge of the global fit. Rows separate hosts of $0.50$--$0.90$ and $0.90$--$1.50\,M_\odot$. Rates are evaluated at solar metallicity and the geometric centre of each period bin. Each cell has a fitted planet amplitude $A$ with a two-sided 68\% profile interval. The solid curve gives the total of the planet (dashed green) and stellar-binary (dotted purple) contributions. Open circles and bars give separately fitted rates in mass-ratio bins and their 68\% profile intervals. Downward arrows give one-sided 95\% upper limits on individual bin rates. Orange triangles mark $13\,M_{\rm J}$ at the geometric centre of each host-mass bin.}
\label{fig:10}
\end{figure}

\begin{figure}[p]
\centering
\includegraphics[width=.90\textwidth]{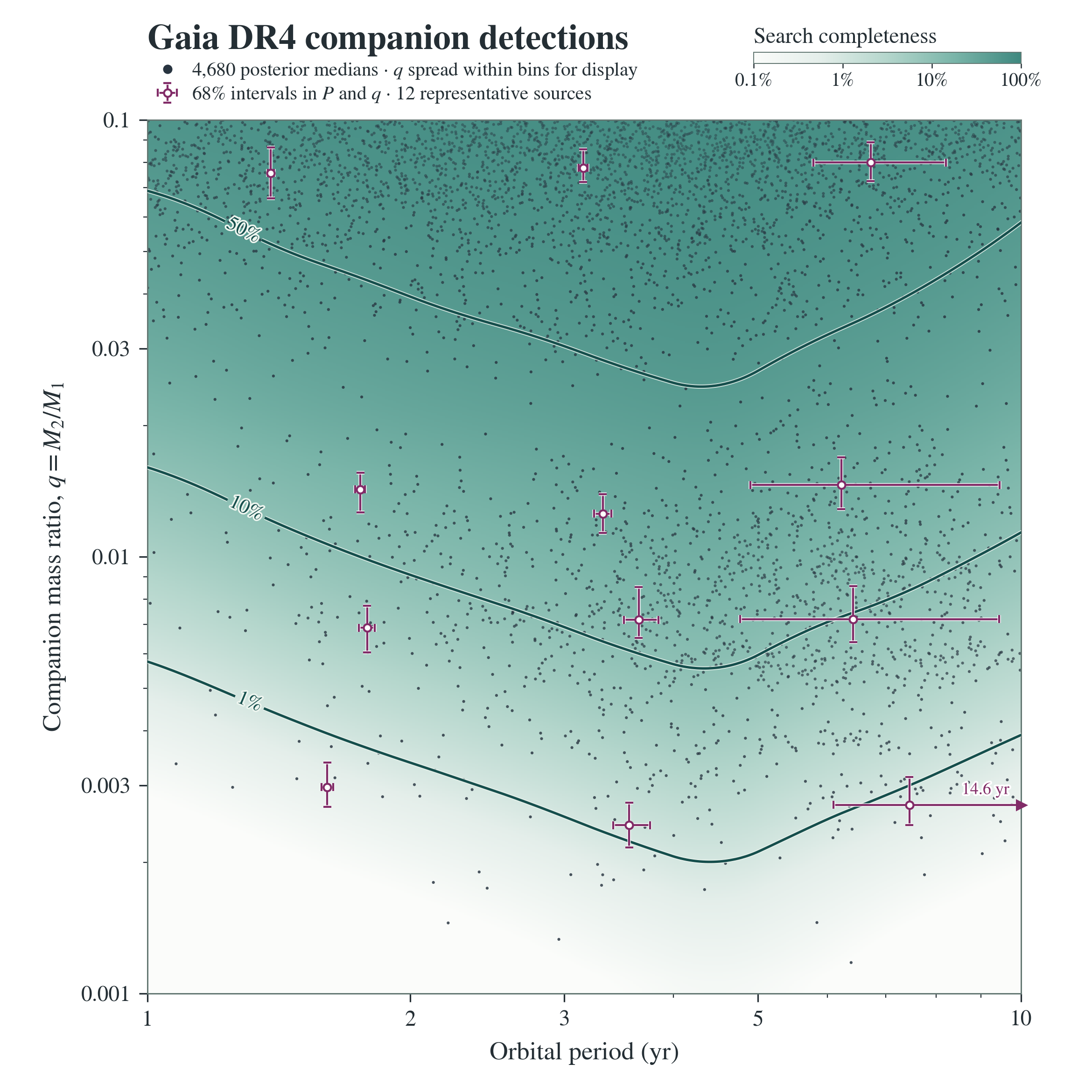}
\caption{\textbf{Completeness of the Gaia DR4 companion search over orbital periods of 1--10 yr.}
Shading gives the probability that a companion of mass ratio $q=M_2/M_1$ and orbital period $P$ enters the vetted single-companion sample, averaged over hosts of $0.50$--$2.00\,M_\odot$ with $-0.45<[\mathrm{M/H}]<+0.45$ and weighted by the fitted eccentricity distribution at each $q$. Contours mark 1\%, 10\% and 50\% completeness.
Points show posterior medians for 4,680 detections with host medians in this range and greater than 50\% probability of belonging to the planetary or stellar-binary population. The mass-ratio medians are spread within their original bins for display.
Open circles mark the unshifted medians of 12 representative detections, one per cell across four equal bins in $\log q$ and three period bins (1--2, 2--5 and 5--10 yr). Horizontal and vertical bars span the 16th to 84th percentiles in $P$ and $q$, respectively.}
\label{fig:11}
\end{figure}
\begin{table}[p]
\centering
\caption{\textbf{Stellar-binary population law.}}
\label{tab:2}
\footnotesize\renewcommand{\arraystretch}{0.96}
\begin{tabular}{@{}lcl@{}}
\hline\hline
Parameter & Estimate & Definition \\
\hline
\multicolumn{3}{@{}l}{\textit{Stellar-binary occurrence density, $f_b$}} \\
$B_0$ & $1.64\pm0.08\%$ & Binary amplitude at $q=0.1$ \\
$\gamma$ & $1.04^{+0.32}_{-0.33}$ & Power-law index in $q$ \\
$q_t$ & $5.36^{+1.75}_{-1.66}\%$ & Exponential taper scale \\
$b_M$ & $1.42\pm0.14$ & Mass exponent of $B$ below $0.90\,M_\odot$ \\
$b_Z$ & $1.44\pm0.09$ & Metallicity exponent of $B$ above solar \\
$b_P$ & $0.341\pm0.027$ & Period exponent of $B$ \\
\multicolumn{3}{@{}l}{\textit{Stellar-binary break locations (jointly fitted)}} \\
$M_b$ & $0.900^{+0.049}_{-0.043}\,M_\odot$ & Mass where $B$ levels off \\
$[\mathrm{M/H}]_b$ & $-0.038^{+0.030}_{-0.035}$ & Metallicity where $B$ starts rising (dex) \\
\hline
\multicolumn{3}{@{}l}{\textit{Stellar-binary eccentricity probabilities, $p_b(e)$}} \\
$w_1$ & $(4.46\pm0.57)\%$ & $0.00\le e<0.20$ \\
$w_2$ & $(30.32\pm1.22)\%$ & $0.20\le e<0.40$ \\
$w_3$ & $(43.21\pm1.36)\%$ & $0.40\le e<0.60$ \\
$w_4$ & $(16.69\pm1.06)\%$ & $0.60\le e<0.80$ \\
$w_5$ & $(2.03\pm0.69)\%$ & $0.80\le e<0.90$ \\
$w_6$ & $(3.29\pm0.62)\%$ & $0.90\le e<0.95$ \\
\hline
\end{tabular}
\par\vspace{4pt}
\begin{minipage}{0.96\columnwidth}\scriptsize
Maximum-likelihood estimates over the Table~\ref{tab:1} domain, with $P_0=10^{0.5}\,\mathrm{yr}$. The six stellar-binary occurrence coefficients and their 68\% profile-likelihood intervals use fixed breaks at $M_b=0.90\,M_\odot$ and $[\mathrm{M/H}]_b=0$. For each coefficient, all other free parameters were refitted. The two break-location rows come from a separate fit in which both breaks were free. The amplitude $B_0$ refers to $M_1=1\,M_\odot$, solar metallicity and $P=P_0$, and is reported per 100 stars per dex in $q$ and per dex in $P$. The stellar-binary density is
\begin{align*}
f_b(q,P\mid M_1,[\mathrm{M/H}]) &= B\left(\frac{q}{0.1}\right)^{\gamma}\exp\!\left(-\frac{q_t}{q}+\frac{q_t}{0.1}\right), \\
\log_{10}\!\left(\frac{B}{B_0}\right) &= b_M\min\!\left[\log_{10}\!\left(\frac{M_1}{M_b}\right),0\right] + b_Z\max([\mathrm{M/H}],0) + b_P\log_{10}\!\left(\frac{P}{P_0}\right).
\end{align*}
The eccentricity density is $p_b(e)=w_i/\Delta e_i$ in eccentricity bin $i$ of width $\Delta e_i$. Each 68\% break-location interval profiles over the other break and all remaining free parameters. The $w_i$ errors propagate the joint five-logit covariance.
\end{minipage}
\end{table}

\clearpage
\section*{Methods}
\label{sec:methods}
\subsection*{Parent sample, companion search, and vetting}
We construct the parent sample from Gaia DR4 sources with observed $G<16$, line-of-sight extinction $A_V<0.05$\,mag \cite{edenhofer_parsec-scale_2024}, finite dereddened colour $(G_{\mathrm{BP}}-G_{\mathrm{RP}})_0$, positive catalogue or non-single-star parallax \cite{arenou_gaia_2026}, low sky-density crowding (below roughly $1.7\times10^5$ Gaia sources per square degree), and at least 12 usable astrometric transits after applying standard CCD quality masks. We require $M_{\mathrm{BP},0}\le4.5+4(G_{\mathrm{BP}}-G_{\mathrm{RP}})_0$ to exclude sources on the white-dwarf and subdwarf sequences. This cut applies to the combined light of unresolved systems, so a main-sequence star with a faint white-dwarf companion can remain in the sample. The resulting parent sample contains 2,066,393 stars, including red giants and red-clump stars.

In Stage~1, we search for orbital motion in the along-scan epoch astrometry of each parent star. We first fit a five-parameter single-star model, allowing for excess astrometric noise, chromaticity and second- and third-order harmonics of the scan angle \cite{holl_gaia_2023}. We then fit circular Keplerian orbits over periods of $0.2\text{--}20$\,yr.

We quantify the improvement over the single-star model using the nominal $F$-test probability $p_F$ of the best-fitting orbit with $P\leq6$\,yr. We select sources with $-\log_{10}p_F>15$. To retain weaker signals with well-defined periodicities, we lower this threshold to 10 if the preferred period over the full search range lies between 0.5 and 5.5\,yr, the orbital fit improves on an acceleration-plus-jerk model, and the reduced $\chi^2$ of the orbital fit is below 2.

A single-orbit fit can absorb astrometric motion from additional companions and thereby bias the inferred mass ratio. We therefore compare one- and two-Keplerian fits to all 250,922 selected sources, allowing $0.2<P<100$\,yr and $0<e<0.95$. We reject 27,167 sources for which the second orbit improves the fit by $2\Delta\ln\mathcal{L}>30$.

We find an excess of fitted periods near one quarter of a year, associated with the Gaia scanning law \cite{holl_gaia_2023}. Within $2\%$ of this period, we find 892 candidates compared with 569 expected from neighbouring periods. We exclude this interval from both the candidate sample and the survey sensitivity. We further exclude seven nearby stars for which uncorrected perspective acceleration \cite{halbwachs_gaia_2023} accounts for more than $20\%$ of the astrometric signal, leaving 222,856 single-companion candidates.

\subsection*{Physical parameter inference}
In Stage~2, each vetted $K=1$ source is fitted with a full Keplerian astrometric orbit using a tempered sequential Monte Carlo sampler over orbital period (log-uniform over $0.2\text{--}100$\,yr), eccentricity (uniform over $0\text{--}0.95$), and phase, analytically marginalizing the linear single-star and Thiele--Innes parameters under a three-scale Gaussian mixture prior ($0.1$, $1.0$, and $10$\,mas) to capture multimodal period posteriors beyond the 5.4\,yr DR4 baseline. The angular photocentre semimajor axis relates to the companion mass ratio $q$ and flux ratio $\ell$ via
\begin{equation}
\label{eq:aph}
\alpha_{\mathrm{ph}} = \varpi\left(\frac{M_1}{M_\odot}\right)^{1/3}\left(\frac{P}{\mathrm{yr}}\right)^{2/3}\frac{|q-\ell|}{(1+q)^{2/3}(1+\ell)},
\end{equation}
where $\varpi$ is the parallax. For the diagnostic colour--magnitude diagrams in Figure~\ref{fig:1}, $q_{\mathrm{dark},80}$ denotes the 80th percentile of the mass-ratio posterior from the orbital fit, computed for a dark companion ($\ell=0$) using an empirical colour--mass relation for the primary.

Physical parameters $\{M_1,[\mathrm{M/H}],q,P,e\}$ are inferred by combining the orbital likelihood with dereddened Gaia photometry compared against PARSEC isochrones \cite{bressan_parsec_2012,chen_improving_2014} empirically recalibrated onto the observed Gaia DR4 single-star colour--magnitude locus. Companion branches allow main-sequence, giant, white dwarf or dark companions, plus a 3\% unresolved third-light channel.
We model white-dwarf companions using the initial--final mass relation of \textcite{cummings_white_2018} and the Montr\'eal cooling sequences of \textcite{bedard_spectral_2020}.

Spectroscopic metallicities are compiled from Gaia RVS \cite{palicio_gaia_2026}, APOGEE DR19 \cite{majewski_apache_2017,sdss_collaboration_nineteenth_2025,meszaros_aspcap_2025} and the LAMOST DR10 M-star catalogue \cite{cui_large_2012,zhao_lamost_2012,du_laspm_2021}, calibrated onto the FGK Gaia RVS scale via wide resolved binaries. Gaia XP photometric metallicities are excluded because single-star templates are biased by unresolved luminous companions. For the 61\% of parent stars (and 53\% of retained single-companion orbits) without spectroscopic $[\mathrm{M/H}]$, metallicity is marginalized using an empirical prior conditioned on vertical height above the Galactic plane, apparent magnitude and absolute magnitude, calibrated on stars without an adopted $[\mathrm{M/H}]$ that have APOGEE, GALAH DR4 \cite{buder_galah_2025} or LAMOST low-resolution spectra \cite{luo_first_2015}. For the 21,554 $K=1$ stars with Gaia epoch RVS spectra \cite{blomme_gaia_2026}, the radial-velocity line-shift and line-width likelihood is included directly alongside an empirical companion-dependent $[\mathrm{M/H}]$ label-loss and blending model, calibrated from resolved wide binaries and independent spectroscopic surveys, in which the light of a companion lowers the measured $[\mathrm{M/H}]$ by $0.07$\,dex above a flux ratio of $0.07$.

\subsection*{Selection function}
To infer companion occurrence rates, we estimate the effective number of stars around which a companion of given mass ratio, period and eccentricity would have been detected. We distinguish detections retained in the single-companion sample from those rejected by the two-orbit veto.

We inject synthetic astrometric orbits into the Gaia epoch measurements of 47,415 stars that did not pass the initial companion search. These stars are drawn by stratified sampling from parents spanning $0.2\text{--}2.0\,M_\odot$. For each star, we perform 2,000 independent injections spanning $0.001<q<0.32$, $0.2<P<100$\,yr and $0<e<0.95$, with isotropic orbital orientations and random phases. We repeat the Stage~1 search on each realization, preserving the actual observing cadence and astrometric noise of each star.

Some stars already exhibit weak periodic signals below the detection threshold. An injected planet can raise the detection statistic above threshold even when the search recovers the pre-existing signal. We exclude such cases from the planet recoveries.

We model the recovery probability using penalized logistic regression as a function of the astrometric signal relative to the measurement noise, orbital period, eccentricity, number of transits, residual scatter, ecliptic latitude, magnitude and pre-injection detection statistic. A separate injection experiment measures the probability that a detected companion survives the two-orbit veto. For luminous companions, we additionally account for the loss of astrometric detections when Gaia partially resolves the pair.

We average the recovery probabilities over each star's posterior distribution in host mass and metallicity. Because the injection library is drawn by stratified sampling from non-triggering stars, we rescale the logistic-regression recovery probabilities across $(M_1,[\mathrm{M/H}],q,P,e)$ (separately for stars with and without spectroscopic $[\mathrm{M/H}]$) to represent the full parent sample, yielding the survey exposures for retained and vetoed detections, $E_{\mathrm{keep}}$ and $E_{\mathrm{veto}}$, respectively.

The resulting search completeness as a function of orbital period and mass ratio is shown with the retained detections in Extended Data Fig.~\ref{fig:11}.

We validated the recovery model on stars withheld from its calibration. Over $0.2<P<10$\,yr, the ratio of observed to predicted recoveries was $0.96\pm0.03$ at $0.001<q<0.0016$ and within 3\% of unity in each higher mass-ratio bin. Rescaling the survey exposure by these ratios changed every planetary occurrence parameter in Table~\ref{tab:1} by less than $0.24\sigma$.

\subsection*{Population model and likelihood}
In Stage~3, we infer the companion distribution from all $N=2{,}066{,}393$ parent stars. For each retained detection, we use the full likelihood of the stellar and orbital parameters, allowing alternative orbital solutions and companion classifications to contribute to the population inference. The numbers of non-detections and sources rejected by the two-orbit veto additionally constrain the normalization of the companion distribution.

The planetary and binary population laws describe companions to main-sequence primaries. We simultaneously fit separate rates for companions to evolved primaries, white-dwarf companions and spurious astrometric detections. For clarity, we suppress these additional contributions in Equation~\ref{eq:lnL}.

We evaluate the contribution of each retained source by reweighting its Stage~2 posterior samples by the ratio of the population density $f_{\boldsymbol{\theta}}$ to the reference prior $\pi_0$ \cite{hogg_inferring_2010,foreman-mackey_exoplanet_2014,loredo_multilevel_2019,mandel_extracting_2019}. The reference prior is uniform in $\log q$, $\log P$ and $e$ over $0.001<q<1$, $0.2<P<100$\,yr and $0<e<0.95$. The resulting multinomial log-likelihood is
\begin{equation}
\label{eq:lnL}
\ln\mathcal{L}(\boldsymbol{\theta})
= \sum_{i=1}^{N_{\mathrm{det}}}
  \ln\!\left[\frac{1}{S_i}\sum_{s=1}^{S_i}
  \frac{f_{\boldsymbol{\theta}}(\boldsymbol{x}_{i,s})}{\pi_0(\boldsymbol{x}_{i,s})}\right]
+ n_0\ln\!\left(1-\frac{k+v}{N}\right)
+ n_v\ln\!\left(\frac{v}{N}\right).
\end{equation}
Here, $\boldsymbol{x}=(M_1,[\mathrm{M/H}],q,P,e)$, and $S_i$ is the number of posterior samples for source $i$. The expected numbers of retained and vetoed detections are
\begin{align*}
k &= \int f_{\boldsymbol{\theta}}(\boldsymbol{x})\,E_{\mathrm{keep}}(\boldsymbol{x})\,\mathrm{d}\boldsymbol{x}, \\
v &= \int f_{\boldsymbol{\theta}}(\boldsymbol{x})\,E_{\mathrm{veto}}(\boldsymbol{x})\,\mathrm{d}\boldsymbol{x} + v_{\mathrm{mult}}.
\end{align*}
The integral in the second expression accounts for single companions rejected by the two-orbit veto. We allow an additional non-negative contribution $v_{\mathrm{mult}}$ from multiple systems, which we profile over in the likelihood. The observed numbers of retained detections, vetoed sources and non-detections are $N_{\mathrm{det}}=222{,}856$, $n_v=27{,}167$ and $n_0=1{,}816{,}370$, respectively.

The parametric population law is fitted over $0.50\text{--}2.00\,M_\odot$, $-0.45<[\mathrm{M/H}]<+0.45$, $0.5\text{--}10$\,yr and $10^{-2.5}<q<0.10$. Given the 5.4-year Gaia DR4 baseline, individual orbital likelihoods can extend well beyond the upper period limit of the population law. We therefore simultaneously fit companion occurrence from 0.2 to 0.5 yr and from 10 to 100\,yr using independent piecewise-constant rates outside the fitted domain. We treat other exterior regions, including the equal-mass binary excess at high $q$, in the same way. Within the fitted domain, $f = f_p\,p_p(e\mid q) + f_b\,p_b(e)$, where
\begin{align}
f_p(q,P\mid M_1,[\mathrm{M/H}]) &= A\,\exp\!\left[-\left(\frac{q}{q_c}\right)^\beta\right], \qquad \log_{10}\!\left(\frac{q_c}{q_{c,0}}\right) = \zeta_Z\,[\mathrm{M/H}], \\
\log_{10}\!\left(\frac{A}{A_0}\right) &= a_M\log_{10}\!\left(\frac{M_1}{M_\odot}\right) + a_Z[\mathrm{M/H}] + a_P\log_{10}\!\left(\frac{P}{P_0}\right) \nonumber \\
&\quad + a_{MZ}[\mathrm{M/H}]\log_{10}\!\left(\frac{M_1}{M_\odot}\right), \\
f_b(q,P\mid M_1,[\mathrm{M/H}]) &= B\left(\frac{q}{0.1}\right)^{\gamma}\exp\!\left(-\frac{q_t}{q}+\frac{q_t}{0.1}\right), \\
\log_{10}\!\left(\frac{B}{B_0}\right) &= b_M\min\!\left[\log_{10}\!\left(\frac{M_1}{M_b}\right),0\right] + b_Z\max([\mathrm{M/H}],0) + b_P\log_{10}\!\left(\frac{P}{P_0}\right),
\end{align}
with reference period $P_0=10^{0.5}\,\mathrm{yr}\simeq3.16\,\mathrm{yr}$ and fixed break positions $M_b=0.90\,M_\odot$ and $[\mathrm{M/H}]=0$ (matching Equation~\ref{eq:fb} with $B$ absorbing the $q=0.1$ pivot factors).
\textcite{chachan_mapping_2026} previously adopted the cutoff factor in Equation~\ref{eq:fp} with $\beta=2$ in predicting Gaia's giant-planet yield.
The equal-density crossover $q_{\mathrm{cross}}$ is defined by $f_p(q_{\mathrm{cross}},P\mid M_1,[\mathrm{M/H}])=f_b(q_{\mathrm{cross}},P\mid M_1,[\mathrm{M/H}])$.
The planetary eccentricity density $p_p(e\mid q)$ is a normalized Beta distribution truncated to $0<e<0.95$ with $\mathrm{logit}\,\mu(q)=\mu_0+\mu_1\log_{10}(q/0.006)$ and $\ln\kappa(q)=\lambda_0+\lambda_1\log_{10}(q/0.006)$, while $p_b(e)$ is a six-bin free histogram.
Table~\ref{tab:1} gives the fitted planetary parameters and Extended Data Table~\ref{tab:2} gives the stellar-binary parameters.

We profiled the planetary coefficients separately in the free- and fixed-$\beta$ joint fits on the same 0.5--10 yr domain.

Nonparametric binned rates in Figure~\ref{fig:2} replace the smooth $q$ dependence with independent piecewise-constant bins in $q$ while fixing within-bin scalings to the global fit and profiling nuisance parameters.

Each panel in Figure~\ref{fig:3} uses a separate joint fit of all its bins, with one cutoff steepness $\beta$ shared across bins and refitted for each panel. Panels a, b, d and e use 1--10 yr. Panels c and f include the 0.5--1 yr bin, with periods below 0.5 yr assigned free exterior rates. Panels a--c fit independent per-bin amplitudes while retaining the shared cutoff law $q_c=q_{c,0}10^{\zeta_Z[\mathrm{M/H}]}$: $q_{c,0}$ and $\zeta_Z$ are refitted for each panel, with no cutoff dependence on host mass or orbital period. Panels d--f fit both amplitudes and cutoff mass ratios independently in each bin. Slopes along binned coordinates retain their global values within each bin; the other free population parameters, eccentricity distributions and exterior occurrence rates are refitted. The crossover points are derived from the fitted planetary and stellar-binary components, with intervals propagated from their joint covariance.

Figure~\ref{fig:4} uses independent rates in 16 bins of $\log q$ over $0.001<q<1$ fitted over $-0.45<[\mathrm{M/H}]<+0.45$ and $0.5\text{--}10$\,yr for spectroscopic hosts, with separate parameters below and above $0.7\,M_\odot$ and each bin assigned its own slopes in metallicity, host mass and period and its own eccentricity distribution.

\subsection*{Model selection and hypothesis tests}

For each population, the 15 candidate terms are the power-law slopes of the amplitude with host mass, metallicity and period, their three pairwise products and three squares, and the slopes of the characteristic mass ratio ($q_c$ or $q_t$) and of the shape parameter ($\beta$ or $\gamma$) with the same three quantities.
Products and squares require the corresponding amplitude slopes.
The amplitude of the binary law may also break in host mass and metallicity, with each break position counted as a parameter.
At each step of the search, we refitted the joint model for every possible addition or removal and accepted the change that most increased $2\ln\mathcal{L}-9k$, where $k$ is the number of parameters, until no change increased it.
Forward and backward searches over 0.2--10 yr selected the same terms. In the 0.5--10 yr fit, we repeated all single-term additions and removals. Each retained occurrence trend met the threshold with the eccentricity parameterizations held fixed (Extended Data Fig.~\ref{fig:5}a,b). The stellar-binary mass--metallicity interaction was the only omitted term to reach the nominal threshold ($2\Delta\ln\mathcal{L}=9.04$, $3.006\sigma$). This fell to $2.01\sigma$ for spectroscopic hosts alone and to $0.91\sigma$ when we applied the host-metallicity offset measured against independent spectra. We omitted the interaction from the adopted law. Including it shifted every planetary coefficient by less than $0.02\sigma$.
Allowing both break locations to vary improves $2\ln\mathcal{L}$ by 1.70 relative to the adopted $0.90\,M_\odot$ and solar-metallicity breaks. For each location, we obtained the $1\sigma$ profile interval by refitting the other break and all remaining free parameters until $2(\ln\mathcal{L}_{\max}-\ln\mathcal{L})=1$ (Extended Data Fig.~\ref{fig:7}a,b).

We tested whether the cutoff occurs at a fixed physical companion mass using a bootstrap calibration of the likelihood-ratio test, with importance sampling to estimate rare-event probabilities.
For $q_c\propto M_1^{\zeta_M}$ at fixed metallicity, a fixed mass ratio and a fixed companion mass correspond to $\zeta_M=0$ and $-1$, respectively.
We compared each hypothesis against the fit with $\zeta_M$ free, profiling the remaining parameters.
The fixed-mass null, $q_c\propto M_1^{-1}$, was fitted separately for common and mass-dependent $\beta$.
Two bootstrap procedures were used.
The catalogue bootstrap resampled detections with weights adjusted to satisfy the fitted null.
The recovery bootstrap replaced probable planets with resampled, reweighted outcomes from the epoch-injection library described below.
Each mock survey was fitted with the mass exponent $\zeta_M$ fixed at $-1$ and free, profiling the nuisance parameters in both fits.
The statistic $T=2(\ln\mathcal{L}_{\rm free}-\ln\mathcal{L}_{\rm null})$ was compared with its observed value, including departures in either direction from $-1$.
Rare tail probabilities were estimated by importance sampling, with weights correcting for the altered sampling probabilities.

The nominal significances for rejecting a fixed physical cutoff were $7.5\sigma$ and $4.0\sigma$ for common and mass-dependent $\beta$, respectively.
The catalogue bootstrap rejected a fixed physical cutoff at equivalent two-sided Gaussian significances of $6.4\sigma$ and $4.1\sigma$, respectively.
The recovery bootstrap gave $7.5\sigma$ and $3.2\sigma$.
In an independent check with mass-dependent $\beta$, 8 of 4,096 ordinary recovery surveys reached or exceeded the observed statistic, giving $p=0.00195$, equivalent to $3.1\sigma$ and consistent with the importance-sampled estimate.
Both calibrations disfavoured a fixed physical cutoff.

To assess the sensitivity of the inferred cutoff steepness to the assumed low-$q$ distribution, we generalize Equation~\ref{eq:fp} to
\[
f_p=A\left(\frac{q}{q_c}\right)^\alpha
\exp\left[-\left(\frac{q}{q_c}\right)^\beta\right].
\]
Motivated by the mass-ratio slope of $-0.39\pm0.22$ inferred from microlensing \cite{zhang_brown-dwarf_2025}, we consider both declining and rising power laws with $\alpha=\pm0.4$.
The nominal rejection of an exponential cutoff increases from $5.7\sigma$ for the adopted flat plateau to $6.8\sigma$ for $\alpha=-0.4$, and decreases to $4.7\sigma$ for $\alpha=+0.4$.

Within the 0.5--10 yr parametric fit domain (1372 planets, summing the membership probabilities of all detections), we verified goodness of fit by introducing free per-cell multipliers across $(q,M_1)$, $(q,[\mathrm{M/H}])$, $(q,P)$ and $(q,e)$, obtaining $p$-values of $0.15$, $0.48$, $0.37$ and $0.10$, respectively, from 96 bootstrap catalogues per axis, with detections reweighted so that the adopted law holds. Jointly adding all 22 omitted candidate terms yields no significant improvement ($p=0.072$ from 96 such catalogues).
In the adopted 0.5--10 yr fit the core planetary parameters ($A_0$, $q_{c,0}$ and $\beta$) each shift by less than $1\sigma$ under variations of the binary-tail parameterization, eccentricity model, survey exposure, host-mass upper limit ($1.5\,M_\odot$), metallicity ceiling ($+0.25$ or $+0.35$), lower mass-ratio limit ($q>0.001$) and period ceiling ($5$ or $6.3\,\mathrm{yr}$). Restricting the fit to stars with spectroscopic $[\mathrm{M/H}]$ alone shifts every planetary parameter by less than $0.5\sigma$.

\subsection*{Bias correction and end-to-end calibration of the cutoff steepness}
The maximum-likelihood estimator of $\beta$ is biased upwards because relatively few planets sample the high-$q$ tail.
A deficit of planets in the tail steepens the fitted cutoff more than an equal excess flattens it.
We estimated the leading-order finite-sample bias from derivatives of the full catalogue likelihood following \textcite{kosmidis_empirical_2024}, accounting for covariance with the other fitted parameters.
Subtracting the estimated bias of $0.039$ reduced the inferred steepness from $2.261$ to $2.222$.
We report this analytically corrected estimate in Table~\ref{tab:1}, retaining the original profile-likelihood uncertainty widths to first order.

A separate source of bias arises from orbital-recovery errors and additional astrometric signals in the epoch data.
Although the two-orbit veto rejects strong secondary signals, residual astrometric motion and measurement noise can perturb the recovered mass ratio and steepen the fitted cutoff.
For the recovery calibration over 0.5--10 yr ($-0.45<[\mathrm{M/H}]<+0.45$, $10^{-2.5}<q<0.10$), we used 26,680 injected companions that passed the Stage~1 trigger, around 15,662 of the non-triggering stars used for the selection function. We added their signals to the measured epoch astrometry and passed them through the two-orbit veto, the Stage~2 orbit fit and the population fit; 24,908 were retained.
Fitting the expected counts from the 26,680 injection trials for an exponential cutoff ($\beta=1$) on a flat plateau in $\log q$ gives $\hat{\beta}=1.09$.

In the 0.5--10 yr simulation calibration, we solved for the intrinsic population law that reproduces the catalogue fit after full end-to-end recovery, incorporating both orbital-recovery and finite-sample biases across 512 mock surveys of the observed size.
This full recovery calibration yields $A_0=2.57\%$, $q_{c,0}=0.893\%$ and $\beta=1.99^{+0.34}_{-0.30}$, which we report separately from the analytical finite-sample correction applied in Table~\ref{tab:1}.

The changes in plateau amplitude, cutoff mass ratio and steepness largely compensate in determining the crossover.
Holding the fitted binary population fixed, we find that the crossover at solar mass, solar metallicity and $P=3.16$\,yr shifts from 0.0183 in the maximum-likelihood fit to 0.0189 under the full recovery calibration.

The separate 0.2--10 yr exponential-cutoff benchmark compares its reference catalogue likelihood ratio with those of 16,384 mock surveys of the observed size, including finite sampling and orbital recovery biases.
For that benchmark we resampled stars from the full 26,740-trial injection library and probabilistically replaced catalogue planets with recovered injections drawn from its best-fitting exponential law.
We fitted each survey twice, with $\beta$ free and fixed at unity, profiling all other parameters.
The median $\hat{\beta}$ was $1.15$, but no mock survey favoured $\beta>1$ as strongly as the data (maximum $2\Delta\ln\mathcal{L}=17.7$ versus 32.1).
Conditional on the fitted null model and injection library, the exact one-sided 95\% binomial upper limit on the false-alarm probability is $1.83\times10^{-4}$ ($>3.56\sigma$).

We calibrated the joint tests of $q_c$ and $\beta$ across terciles using 128 mock surveys over 0.5--10 yr with a common cutoff.
We found no significant departures from the adopted $(q_c,\beta)$ law across terciles of host mass, metallicity or orbital period, either with $q_c$ and $\beta$ both free ($p=0.14$, $0.91$ and $0.62$, respectively) or with only $\beta$ free (nominal likelihood-ratio tests, Extended Data Fig.~\ref{fig:6}c--e).
In the 512 calibration surveys, the fitted slopes recovered their injected values to within $0.19$ ($a_M$, $a_Z$ and $a_P$), $0.66$ ($a_{MZ}$) and $0.05$ ($\zeta_Z$), each within the $1\sigma$ uncertainty.

\subsection*{Eccentricity dependence on mass ratio}
We tested whether the fraction of planets with $e<0.2$ depends on mass ratio by comparing a logistic function of $\log q$ with a constant fraction ($2\Delta\ln\mathcal{L}=33.4$, $5.8\sigma$, Extended Data Fig.~\ref{fig:5}c).
To validate the 0.5--10 yr eccentricity trend, we reweighted the 26,680 calibration injections to a $q$-independent eccentricity distribution. Mock surveys drawn from them define the 68\% reference band in Extended Data Fig.~\ref{fig:5}c, and the largest $2\Delta\ln\mathcal{L}$ among 192 constant-eccentricity mock surveys was $10.1$ (versus $33.4$ in the data).

\subsection*{Mass-ratio distributions within the amplitude bins}
For each cell of Figure~\ref{fig:3}a--c, we fitted a free occurrence rate in each of ten mass-ratio bins over $0.001<q<0.1$, using the global law for the relative weights within each bin. We profiled the other rates jointly. The host-mass grid in Extended Data Fig.~\ref{fig:8} compares these estimates with the planet and stellar-binary fits at the reference mass and metallicity of each cell.

For both the host-mass grid and the metallicity grid (Extended Data Fig.~\ref{fig:9}), we averaged each fitted component uniformly in $\log P$ from 1 to 10 yr using its own period slope. The binned fit assigned separate nuisance rates to periods below 1 yr. Where a cell yielded only an upper limit on $A$, we also evaluated the total rate with that cell's amplitude fixed at its one-sided 95\% profile endpoint and all remaining free parameters refitted.

For the period grid (Extended Data Fig.~\ref{fig:10}), we evaluated both components at solar metallicity and the geometric centre of each of the six period bins. The within-bin weights refer the binned rates to the same metallicity and period.

\subsection*{Comparison with microlensing}
For the comparison with \textcite{zhang_brown-dwarf_2025}, we fitted 76 companions in 74 KMTNet and MOA-II microlensing events, accounting for survey sensitivity, measurement uncertainties and the relative weights of degenerate solutions. We fitted Equation~\ref{eq:fp} at fixed $\beta=2$ over $0.001<q<0.02$, allowing an independent constant occurrence density per logarithmic mass-ratio interval over $0.02\le q<0.04$. Both intervals share a fitted power-law dependence on projected separation.

\newpage
\section*{Acknowledgements}
I thank Josh Winn and Adam Burrows for helpful discussions.
The Main Text is primarily written and edited by the author, with minimal AI assistance.
The figure/table captions and parts of the Methods section are written by AI.
The analysis is executed with agentic AI tools including Anthropic Claude, Google Gemini, and OpenAI GPT.

This work has made use of data from the European Space Agency (ESA) mission \textit{Gaia} (\url{https://www.cosmos.esa.int/gaia}), processed by the \textit{Gaia} Data Processing and Analysis Consortium (DPAC, \url{https://www.cosmos.esa.int/web/gaia/dpac/consortium}).
Funding for the DPAC has been provided by national institutions, in particular the institutions participating in the \textit{Gaia} Multilateral Agreement.

Support for this work was provided by NASA through the NASA Hubble Fellowship grant HST-HF2-51593 awarded by the Space Telescope Science Institute, which is operated by the Association of Universities for Research in Astronomy, Inc., for NASA, under contract NAS5-26555.

\section*{Author contributions}
I conceived the analysis, steered AI agents to execute the analysis step by step, cross-examined and interpreted the results, and wrote the main text.

\section*{Code and Data availability}
This study is based on publicly available data from the ESA \textit{Gaia} Data Release 4 archive (\url{https://gea.esac.esa.int/archive/}), together with public spectroscopic catalogues from APOGEE DR19, LAMOST DR10 and GALAH DR4, and the three-dimensional dust extinction map of \textcite{edenhofer_parsec-scale_2024}.

Code and derivative data products associated with this analysis will be deposited in a public repository.

\section*{Additional information}
\noindent Correspondence should be addressed to Keming Zhang (\href{mailto:kemingz@ias.edu}{kemingz@ias.edu}).

\newpage
\FloatBarrier
\setlength{\bibitemsep}{3pt plus 1pt minus 1pt}
\printbibliography

\end{document}